\documentclass[%
 reprint,
 amsmath,amssymb,
 aps,
pra,
]{revtex4-2}

\usepackage{graphicx}
\usepackage{dcolumn}
\usepackage{bm}
\usepackage{upgreek}

\begin{document}

\preprint{APS/123-QED}

\title{Hilbert-Schmidt orthogonality for optical Stokes communications}

\author{Ayman F. Abouraddy}
\email{raddy@creol.ucf.edu}
\author{Bahaa E. A. Saleh}%
\affiliation{CREOL, The College of Optics \& Photonics, University of Central Florida, Orlando, Florida 32816, USA}%

\date{\today}

\begin{abstract}
Orthogonal modes are key to optical communications because they can be uniquely separated (demultiplexed) at a receiver after being encoded with independent data streams and combined (multiplexed) at the transmitter. Consequently, the number of multiplexed data streams is typically equal to the number of orthogonal modes available in any physical degree-of-freedom of the field---whether spectral/temporal, spatial, or polarization. By contrast, we have recently proposed a scheme called Stokes communications (S-Comm) that exploits partially coherent light and delivers dense optical communications by multiplexing $\mathcal{O}(N^{2})$ data streams in $N$~orthogonal modes. Because the data streams are uniquely recovered at the receiver, the distinct $\mathcal{O}(N^{2})$ field components supporting them must be orthogonal in some sense, although they are not conventionally orthogonal. We show here that S-Comm relies on fields that are `Hilbert-Schmidt orthogonal' (HS-orthogonal), defined in terms of the vanishing of the trace of a particular product of their associated coherence matrices. We show that $N$~orthogonal modes can support $N^{2}-1$ HS-orthogonal fields. For two modes ($N=2$), the three HS-orthogonal field configurations correspond to geometrically orthogonal points on the Poincar{\'e} sphere, which we denote a `coherence triad'. We show that the weighted degrees of coherence of mutually uncorrelated HS-orthogonal fields can be recovered after the fields are combined via appropriate unitary transformations followed by differential detection, thus enabling for optical communications without cross-talk. In other words, HS-orthogonality is the underlying logic of dense S-Comm.
\end{abstract}

\maketitle


\section{Introduction}

It is well-known that a partially coherent optical field spanned by $N_{\mathrm{f}}$~modes has a higher information-carrying capacity than a coherent field spanned by the same modes \cite{Waller12NP,Nardi22OL,Abouraddy26AOP,Abouraddy26JOSAA1,Abouraddy26JOSAA2}. This can be understood by reference to the number of real parameters required to uniquely identify the field in these two distinct classes. A coherent field is represented by an $N_{\mathrm{f}}\times1$ vector that requires $\mathcal{O}(N_{\mathrm{f}})$ real parameters for its unique identification. By contrast, a partially coherent field spanned by the same modes is described by an $N_{\mathrm{f}}\times N_{\mathrm{f}}$ Hermitian coherence matrix that requires $\mathcal{O}(N_{\mathrm{f}}^{2})$ real parameters for its identification \cite{Waller12NP,Abouraddy26AOP} -- such as the $N_{\mathrm{f}}^{2}$ modal Stokes parameters (SPs) \cite{Abouraddy26JOSAA1,Abouraddy26JOSAA2}. This general observation suggests a fascinating prospect for optical communications. Conventionally, the amplitude of modes are modulated to multiplex data streams in optical communications \cite{Agrawal21Book}, as done in polarization multiplexing \cite{Ip07JLT}, wavelength-division multiplexing \cite{Brackett90IEEEJSAC}, and spatial-mode multiplexing \cite{Winzer13chapter,Richardson13NP,Li14AOP,Willner15AOP}, in which case $N_{\mathrm{f}}$~modes multiplex $N_{\mathrm{f}}$~data streams. We have recently proposed the use of partially coherent light to multiplex $N_{\mathrm{D}}=N_{\mathrm{f}}^{2}-1$ data streams by modulating the modal SPs instead, leading to a scheme for \textit{dense} optical communications that we have called `Stokes communications' (S-Comm) \cite{Abouraddy26JOSAA1,Abouraddy26JOSAA2}.

There is a counter-intuitive aspect of S-Comm that needs to be elucidated. At the S-Comm transmitter, each data stream modulates one of $N_{\mathrm{D}}=N_{\mathrm{f}}^{2}-1$ field configurations before being multiplexed into $N_{\mathrm{f}}$~physical modes. At the S-Comm receiver, these $N_{\mathrm{f}}$~modes are uniquely separated back into $N_{\mathrm{D}}$~field configurations from which we recover the data streams without crosstalk. However, because the field is spanned by only $N_{\mathrm{f}}$ orthogonal modes, the $N_{\mathrm{D}}$ fields encoding the data streams correspond -- by necessity -- to physically \textit{non-orthogonal} field configurations. Yet, to uniquely separate the field into $N_{\mathrm{D}}>N_{\mathrm{f}}$~components without cross-talk, they must be orthogonal in some other sense.

For simplicity, consider the polarization degree of freedom (DoF) spanned by $N_{\mathrm{f}}=2$ modes denoted $|\mathrm{H}\rangle$ and $|\mathrm{V}\rangle$ that are orthogonal $\langle \mathrm{H}|\mathrm{V}\rangle=0$ (adopting the Dirac notation \cite{Abouraddy26AOP}). One can modulate the amplitude of each polarization mode, combine them via a polarizing beam splitter (PBS) into a single spatial mode, and then subsequently separate the two polarization modes uniquely via a second PBS. This is the basis for conventional polarization multiplexing \cite{Ip07JLT,Agrawal21Book}. In S-Comm, $N_{\mathrm{D}}=3$ data streams are multiplexed in the $2\times2$ polarization coherence matrix \cite{Abouraddy26JOSAA1}. The polarization modes encoding these data streams obviously can\textit{not} be conventionally orthogonal to each other (only two such polarization modes exist). How can we thus uniquely separate these three non-orthogonal polarization modes at the receiver and recover the data streams without crosstalk?

Here we show that the field configurations supported by $N_{\mathrm{f}}$~modes and used to encode $N_{\mathrm{D}}$ data streams in S-Comm are \textit{Hilbert-Schmidt orthogonal} (`HS-orthogonal' henceforth) \cite{Falkoff51JOSA,Fano54PR,Fano57RMP,Schwinger60PNAS,Hioe81PRL,Miller19AOP,Siewert22JPC}. HS-orthogonality of two partially coherent fields is defined as the vanishing of the trace of the product of the associated coherence matrices. A linear vector space spanned by $N_{\mathrm{f}}$~modes can feature a maximum of $N_{\mathrm{f}}$ conventionally orthogonal modes. However, one may construct upon this vector space a new linear vector space of $N_{\mathrm{f}}\times N_{\mathrm{f}}$ Hermitian matrices associated with partially coherent fields. Bimodal fields offer a useful geometric picture: HS-orthogonal fields are represented by vectors that are \textit{geometrically orthogonal} on the Poincar{\'e} sphere, whereas \textit{conventionally orthogonal} fields are represented on antipodes of the Poincar{\'e} sphere. In this new linear vector space, $N_{\mathrm{D}}=N_{\mathrm{f}}^{2}-1$ HS-orthogonal field configurations are supported by the $N_{\mathrm{f}}$~modes. We show that superposing $N_{\mathrm{D}}$~mutually uncorrelated, HS-orthogonal fields allows us to isolate the weighted degree of coherence of each of the $N_{\mathrm{D}}$ multiplexed HS-orthogonal fields via appropriate unitary transformations followed by differential detection. Therefore, temporally modulating the relative weights and/or the degree of coherence of these HS-orthogonal fields (that are -- of course -- \textit{not} orthogonal in the conventional sense) allows for transmitting $N_{\mathrm{D}}$ data streams over only $N_{\mathrm{f}}$~modes without crosstalk. Consequently, the concept of HS-orthogonality provides the foundation for the new scheme of dense optical communications we call S-Comm utilizing multimode partially coherent light.

\section{Bimodes and orthogonality}

\begin{figure}[t!]
\centering
\includegraphics[width=8.8cm]{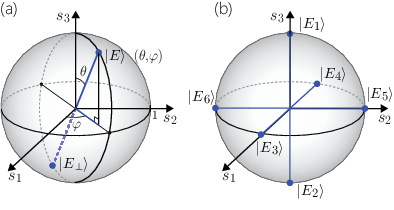}
\caption{(a) Representation of a generic coherent bimode $|E\rangle$ (Eq.~\ref{eq:GeneralCoherentBimode}) on the surface of the unity-radius Poincar{\'e} sphere (PS). By extending the line connecting $|E\rangle$ to the origin, the line intersects with the PS in $|E_{\perp}\rangle$ (Eq.~\ref{eq:PerpendicularVector}). (b) Representation of the bimodes in Eq.~\ref{eq:CoherentBimodeExamples} on the PS surface. Each of the conventionally orthogonal pairs $\{|E_{1}\rangle,|E_{2}\rangle\}$, $\{|E_{3}\rangle,|E_{4}\rangle\}$, and $\{|E_{5}\rangle,|E_{6}\rangle\}$ are represented by two points lying on the ends of a line passing through the origin.}
\label{Fig:CoherentBimodesOnPS}
\end{figure}

A coherent optical field spanned by $N_{\mathrm{f}}$~modes is commonly represented as an $N_{\mathrm{f}}\times1$ vector (e.g., $N_{\mathrm{f}}$~OAM modes \cite{Milione11PRL}). Denoting the modes $\{|1\rangle,|2\rangle,\cdots,|N_{\mathrm{f}}\rangle\}$ in the Dirac notation \cite{Abouraddy26AOP}, the field is expressed in this basis as $|E\rangle=\sum_{j=1}^{N_{\mathrm{f}}}E_{j}|j\rangle$. When $N_{\mathrm{f}}=2$, we call the field a \textit{bimode} \cite{Saleh25book}, $|E\rangle=E_{1}|1\rangle+E_{2}|2\rangle$:
\begin{equation}\label{eq:GeneralCoherentBimode}
|E\rangle=E_{1}\left(\!\!\begin{array}{c}1\\0\end{array}\!\!\right)+E_{2}\left(\!\!\begin{array}{c}0\\1\end{array}\!\!\right)=\left(\!\!\begin{array}{c}E_{1}\\E_{2}\end{array}\!\!\right)=\left(\begin{array}{c}\cos\tfrac{\theta}{2}\\e^{i\varphi}\sin\tfrac{\theta}{2}\end{array}\right),
\end{equation}
where $\theta$ and $\varphi$ are two angular coordinates for a point on the surface of the Poincar{\'e} sphere (PS) of unity radius representing the bimode in a spherical coordinate system [Fig.~\ref{Fig:CoherentBimodesOnPS}(a)]. Note that the mapping $(\theta,\varphi)\rightarrow(-\theta,\varphi+\pi)$ leaves $|E\rangle$ invariant in this space, which we refer to as `Stokes space'. We will return in Section~\ref{sec:Multidimensional} to the scenario where $N_{\mathrm{f}}>2$.

The length of the vector $|E\rangle$ associated with the bimode is normalized, $\langle E|E\rangle=1$, and the inner product is defined as usual \cite{Abouraddy26AOP}. Two bimodes $|E\rangle=\left(\!\!\begin{array}{c}E_{1}\\E_{2}\end{array}\!\!\right)$ and $|E_{\perp}\rangle=\left(\!\!\begin{array}{c}E_{3}\\E_{4}\end{array}\!\!\right)$ are \textit{orthogonal} when their inner product vanishes: $\langle E_{\perp}|E\rangle=E_{3}^{*}E_{1}+E_{4}^{*}E_{2}=0$. Crucially, any bimode $|E\rangle$ (Eq.~\ref{eq:GeneralCoherentBimode}) has a unique orthogonal bimode $|E_{\perp}\rangle$, within a multiplicative complex constant, where:
\begin{equation}\label{eq:PerpendicularVector}
|E_{\perp}\rangle=\left(\begin{array}{c}E_{2}^{*}\\-E_{1}^{*}\end{array}\right)=\left(\begin{array}{c}\sin\tfrac{\theta}{2}\\-e^{i\varphi}\cos\tfrac{\theta}{2}\end{array}\right).
\end{equation}
In Stokes space, the orthogonal bimode $|E_{\perp}\rangle$ is obtained from $|E\rangle$ via the mapping $(\theta,\varphi)\rightarrow(\theta+\pi,\varphi)$; i.e., $|E\rangle$ and $|E_{\perp}\rangle$ are represented on the PS surface by two points that lie of the same line passing through the origin and intersecting with the PS surface on opposing sides of the origin [Fig.~\ref{Fig:CoherentBimodesOnPS}(a)]. Consequently, orthogonal bimodes are \textit{not} represented geometrically as orthogonal in Stokes space. Consider the following bimodes:
\begin{eqnarray}\label{eq:CoherentBimodeExamples}
|E_{1}\rangle\!\!\!&=&\!\!\!\!\left(\begin{array}{c}1\\0\end{array}\right)\!,\;
|E_{2}\rangle=\left(\begin{array}{c}0\\1\end{array}\right)\!,\;
|E_{3}\rangle=\tfrac{1}{\sqrt{2}}\!\left(\begin{array}{c}1\\1\end{array}\right)\!,\nonumber\\
|E_{4}\rangle\!\!\!&=&\!\!\!\!\tfrac{1}{\sqrt{2}}\!\left(\!\!\!\begin{array}{c}1\\-1\end{array}\!\!\!\right)\!,\;
|E_{5}\rangle=\tfrac{1}{\sqrt{2}}\!\left(\!\!\!\begin{array}{c}1\\i\end{array}\!\!\!\right)\!,\;
|E_{6}\rangle=\tfrac{1}{\sqrt{2}}\!\left(\!\!\!\begin{array}{c}1\\-i\end{array}\!\!\!\right)\!.
\end{eqnarray}
The bimodes $|E_{1}\rangle$ and $|E_{2}\rangle$ that lie at the north and south poles of the PS, respectively, are physically orthogonal $\langle E_{1}|E_{2}\rangle=0$, although they are \textit{not} geometrically orthogonal; and similarly for the pair $|E_{3}\rangle$ and $|E_{4}\rangle$, and for $|E_{5}\rangle$ and $|E_{6}\rangle$. By contrast, the bimodes $|E_{1}\rangle$ and $|E_{3}\rangle$ are \textit{not} orthogonal $|\langle E_{1}|E_{2}\rangle|\neq0$, although they \textit{are} geometrically orthogonal; and similarly for all bimodes besides the orthogonal pairings. We show below that HS-orthogonal fields are associated with \textit{geometrically orthogonal} vectors in Stokes space.

\section{Partially coherent bimodes}

\subsection{Coherence matrix for a bimode}

In general, an optical field spanned by $N_{\mathrm{f}}$~modes is partially coherent when the modal coefficients are random variables, a configuration we have called `structured coherence' \cite{Abouraddy26OPN,Abouraddy26AOP}. The field is then described by an $N_{\mathrm{f}}\times N_{\mathrm{f}}$ Hermitian, positive semi-definite, unity-trace coherence matrix $\mathbf{G}$. A partially coherent \textit{bimode} has the $2\times2$ coherence matrix $\mathbf{G}=\left(\!\!\begin{array}{cc}G_{11}&G_{12}\\G_{21}&G_{22}\end{array}\!\!\right)$, where $G_{jk}=\langle E_{j}E_{k}^{*}\rangle$, $j,k=1,2$, $\langle\cdot\rangle$ is an ensemble average, $G_{11}$ and $G_{22}$ are real, $G_{21}=G_{12}^{*}$, the eigenvalues $\lambda_{1}$ and $\lambda_{2}$ of $\mathbf{G}$ are real, $\lambda_{1},\lambda_{2}\geq0$, $G_{11},G_{22}\geq0$, and $\mathrm{Tr}\{\mathbf{G}\}=G_{11}+G_{22}=\lambda_{1}+\lambda_{2}=1$. The diagonal elements $G_{11}$ and $G_{22}$ are the modal weights, which are the fractions of the total power associated with the two modes, whereas the complex off-diagonal element $G_{12}$ is not directly observable but instead dictates the interference visibility when the two modes are superposed. We define the degree of coherence $D$ of $\mathbf{G}$ \cite{Wolf07Book,Halder21OL,Abouraddy19Optica}: $D=\lambda_{1}-\lambda_{2}$, with $\lambda_{1}\geq\lambda_{2}$ and $0\leq D\leq1$; $D=1$ corresponds to coherent bimodes, whereupon $\mathbf{G}=|E\rangle\langle E|=\frac{1}{2}\left(\!\!\begin{array}{cc}1+\cos\theta&e^{-i\varphi}\sin\theta\\e^{i\varphi}\sin\theta&1-\cos\theta\end{array}\!\!\right)$ factorizes into an outer product \cite{Gamo64PO}; $D=0$ corresponds to incoherent bimodes with $\mathbf{G}=\tfrac{1}{2}\hat{\mathbb{I}}_{2}$, where $\hat{\mathbb{I}}_{2}$ is the $2\times2$ identity matrix; and the bimode is partially coherent otherwise. 

\subsection{Stokes parameters for a bimode}

We make use of two parameterizations for a partially coherent bimode $\mathbf{G}$. The \textit{first} parameterization is in terms of Stokes parameters (SPs), denoted $\{s_{j}\}$, which are the real expansion coefficients of $\mathbf{G}$ in terms of Pauli matrices:
\begin{equation}\label{eq:SPs}
\mathbf{G}=\frac{1}{2}\sum_{j=0}^{3}s_{j}\hat{\sigma}_{j}=\frac{1}{2}\left(\begin{array}{cc}s_{0}+s_{3}&s_{1}-is_{2}\\s_{1}+is_{2}&s_{0}-s_{3}\end{array}\right),
\end{equation}
where the Pauli matrices $\{\hat{\sigma}_{j}\}$ are:
\begin{equation}
\hat{\sigma}_{1}=\left(\begin{array}{cc}0&1\\1&0\end{array}\right),\;
\hat{\sigma}_{2}=\left(\begin{array}{cc}0&-i\\i&0\end{array}\right),\;
\hat{\sigma}_{3}=\left(\begin{array}{cc}1&0\\0&-1\end{array}\right),
\end{equation}
$\hat{\sigma}_{0}=\hat{\mathbb{I}}_{2}$ and $s_{0}=1$. Two properties of the Pauli matrices are key: $\mathrm{Tr}\{\hat{\sigma}_{j}\}=0$ and $\mathrm{Tr}\{\hat{\sigma}_{j}\hat{\sigma}_{k}\}=2\delta_{jk}$, $j,k=1,2,3$, which allow extracting the SPs via $s_{j}=\mathrm{Tr}\{\hat{\sigma}_{j}\mathbf{G}\}$. The bound $s_{1}^{2}+s_{2}^{2}+s_{3}^{2}\leq1$ guarantees the positive semi-definiteness of $\mathbf{G}$. We thus write:
\begin{equation}
\mathbf{G}=\frac{1}{2}\left\{\hat{\mathbb{I}}_{2}+\vec{s}\cdot\vec{\sigma}\right\},
\end{equation}
where $\vec{\sigma}=(\hat{\sigma}_{1},\hat{\sigma}_{2},\hat{\sigma}_{3})$, and we denote $\vec{s}=(s_{1},s_{2},s_{3})$ the Stokes vector represented geometrically as a 3D vector in the real `Stokes space' [Fig.~\ref{Fig:PartiallyCoherentBimodesOnPS}(a)]. The length of the Stokes vector $\vec{s}$ is $||\vec{s}||=\sqrt{\vec{s}\cdot\vec{s}}=D$, so that $\tfrac{1}{D}\vec{s}$ is a unit-length vector.

\subsection{Angular representation of a bimode}

\begin{figure}[t!]
\centering
\includegraphics[width=8.8cm]{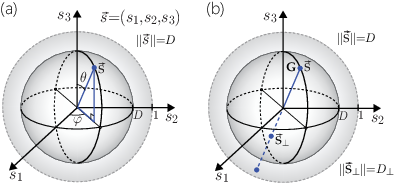}
\caption{(a) Representation of a bimode $\mathbf{G}$ of degree of coherence $D$ in Stokes space $(s_{1},s_{2},s_{3})$ as a point on a PS of radius $D$ and angular coordinates $(\theta,\varphi)$. (b) Bimode orthogonality. The bimodes $\mathbf{G}$ and $\mathbf{G}_{\perp}$ are orthogonal if they lie on the same straight line passing through the origin and are on opposite sides of it. They need not have the same degree of coherence; i.e., they can lie on surfaces of different-radii PSs.}
\label{Fig:PartiallyCoherentBimodesOnPS}
\end{figure}

The \textit{second} parameterization of $\mathbf{G}$ takes the form:
\begin{equation}\label{eq:GenericPartiallyCoherentBimode}
\mathbf{G}=\frac{1}{2}\left(\begin{array}{cc}1+D\cos\theta&e^{-i\varphi}D\sin\theta\\e^{i\varphi}D\sin\theta&1-D\cos\theta\end{array}\right),
\end{equation}
where $\theta$ and $\varphi$ are two angular parameters. This representation results from a unitary transformation $\hat{U}$ (`unitary' for brevity) of a diagonal bimode $\mathbf{G}^{\mathrm{D}}=\left(\!\!\begin{array}{cc}\lambda_{1}&0\\0&\lambda_{2}\end{array}\!\!\right)$, $\mathbf{G}=\hat{U}\mathbf{G}^{\mathrm{D}}\hat{U}^{\dagger}$, where:
\begin{equation}\label{eq:GeneralU}
\hat{U}=\left(\begin{array}{cc}\cos\tfrac{\theta}{2}&-e^{-i\varphi}\sin\tfrac{\theta}{2}\\e^{i\varphi}\sin\tfrac{\theta}{2}&\cos\tfrac{\theta}{2}\end{array}\right).
\end{equation}
The relationship between the SPs and this angular representation is straightforward. A partially coherent bimode is represented by a point on a PS of radius $D$, with $s_{1}=D\sin\theta\cos\varphi$, $s_{2}=D\sin\theta\sin\varphi$, and $s_{3}=D\cos\theta$. Therefore, the components of the Stokes vector $\vec{s}=(s_{1},s_{2},s_{3})$ are the coordinates of the point representing the bimode in Stokes space in a Cartesian coordinate system, and $(D,\theta,\varphi)$ represents the same point in this space in a spherical coordinate system [Fig.~\ref{Fig:PartiallyCoherentBimodesOnPS}(a)]. 

\subsection{Orthogonality of partially coherent bimodes}

We take inspiration from the observation that orthogonal coherent bimodes lie on a line passing through the origin in Stokes space to extend this definition of orthogonality to partially coherent bimodes. Two bimodes $\mathbf{G}$ and $\mathbf{G}_{\perp}$ are orthogonal when:
\begin{equation}\label{eq:ConvOrthogonalBimodes}
\frac{1}{D}\vec{s}\cdot\frac{1}{D_{\perp}}\vec{s}_{\perp}=-1,
\end{equation}
where $\vec{s}$ and $\vec{s}_{\perp}$ are the Stokes vectors associated with the bimodes $\mathbf{G}$ and $\mathbf{G}_{\perp}$, with degrees of coherence $D$ and $D_{\perp}$, respectively (in general $D\neq D_{\perp}$). That is, $\vec{s}$ and $\vec{s}_{\perp}$ lie on the same line passing through the origin on opposite sides of it. Starting with $\mathbf{G}$ (Eq.~\ref{eq:GenericPartiallyCoherentBimode}), the mapping $(\theta,\varphi)\rightarrow(\theta+\pi,\varphi)$ implemented by the unitary $\hat{W}=\left(\!\!\begin{array}{cc}0&e^{-i\varphi}\\-e^{i\varphi}&0\end{array}\!\!\right)$, yields:
\begin{equation}\label{eq:GBimodeOrthogonal}
\mathbf{G}_{\perp}=\hat{W}\mathbf{G}\hat{W}^{\dagger}=\frac{1}{2}\left(\!\!\begin{array}{cc}
1-D_{\perp}\cos\theta&-D_{\perp}e^{-i\varphi}\sin\theta\\
-D_{\perp}e^{i\varphi}\sin\theta&1+D_{\perp}\cos\theta
\end{array}\!\!\right)\!,
\end{equation}
expressed here with a different degree of coherence $D_{\perp}$ for $\mathbf{G}_{\perp}$ than for $\mathbf{G}$. In this conception, coherent and partially coherent bimodes can be orthogonal according to Eq.~\ref{eq:ConvOrthogonalBimodes}. Moreover, this definition associates with any bimode a one-parameter family of orthogonal bimodes (Eq.~\ref{eq:GBimodeOrthogonal}) that have different values of $D_{\perp}$.

\subsection{Differential detection of bimodes}

Directing the two modes underpinning a bimode to a pair of detectors, the power associated with mode $|1\rangle$ is $I_{1}=G_{11}=\tfrac{1}{2}\{1+s_{3}\}$ and that for $|2\rangle$ is $I_{2}=G_{22}=\tfrac{1}{2}\{1-s_{3}\}$, with $I_{1}+I_{2}=1$. We define the modal difference $\Delta=I_{1}-I_{2}$ between the modal weights (which we refer to henceforth as the \textit{differentia}). In this differential detection scheme, the differentia is $\Delta=s_{3}=D\cos\theta$, which is the vertical coordinate of a point representing a bimode in Stokes space. The differentia for two orthogonal bimodes $\mathbf{G}$ (Eq.~\ref{eq:GenericPartiallyCoherentBimode}) and $\mathbf{G}_{\perp}$ (Eq.~\ref{eq:GBimodeOrthogonal}), are $\Delta=D\cos\theta$ and $\Delta_{\perp}=-D_{\perp}\cos\theta$, so that $\Delta_{\perp}=-\Delta$ if $D=D_{\perp}$.

\subsection{Diagonalizing a bimode}

When the bimode traverses a unitary, its angular parameters $(\theta,\varphi)$ change while $D$ is invariant, so that the differentia changes. It is straightforward to show that the maximum differentia in this case is $\Delta_{\mathrm{max}}=D$, which is achieved via the unitary $\hat{V}$:
\begin{equation}
\hat{V}=\left(\begin{array}{cc}\cos\tfrac{\theta}{2}&e^{-i\varphi}\sin\tfrac{\theta}{2}\\-e^{i\varphi}\sin\tfrac{\theta}{2}&\cos\tfrac{\theta}{2}\end{array}\right)=\hat{U}^{\dagger},
\end{equation}
where $\hat{U}$ is given in Eq.~\ref{eq:GeneralU}. The unitary $\hat{V}$ rotates the point representing the bimode on the PS to coincide with the $s_{3}$-axis: $\hat{V}\mathbf{G}\hat{V}^{\dagger}=\tfrac{1}{2}\left(\!\!\begin{array}{cc}1+D&0\\0&1-D\end{array}\!\!\right)=\mathbf{G}^{\mathrm{D}}$, with $\tfrac{1}{2}(1+D)=\lambda_{1}$ and $\tfrac{1}{2}(1-D)=\lambda_{2}$. In other words, maximizing the differentia $\Delta$ \textit{diagonalizes} the bimode \cite{Miller19AOP}.

\subsection{Symmetrizing a bimode}

Another condition of interest is when the bimode lies on the PS equator $\theta=\tfrac{\pi}{2}$, whereupon $\mathbf{G}=\tfrac{1}{2}\left(\!\!\begin{array}{cc}1&De^{-i\varphi}\\De^{i\varphi}&1\end{array}\!\!\right)$ and a null is therefore recorded in the differentia $\Delta=0$. We refer to such a bimode as a \textit{symmetrized} bimode.

In summary, in a differential detection system that records $\Delta=G_{11}-G_{22}$, the differentia is a null for symmetrized bimodes, is maximized for diagonalized bimodes after the unitary $\hat{V}$ ($\mathbf{G}\rightarrow\mathbf{G}^{\mathrm{D}}$), and its sign switches after the unitary $\hat{W}$ ($\mathbf{G}\rightarrow\mathbf{G}_{\perp}$).

\section{Hilbert-Schmidt orthogonality for bimodes}\label{sec:HSbimodes}

\subsection{Definition of Hilbert-Schmidt orthogonality for partially coherent bimodes}

Although the vector $|E\rangle$ and the coherence matrix $\mathbf{G}$ are both defined over the same two modes $|1\rangle$ and $|2\rangle$, $|E\rangle$ is represented in a two-dimensional Hilbert space, whereas $\mathbf{G}$ inhabits a three-dimensional Hilbert space [the Stokes space in Fig.~\ref{Fig:PartiallyCoherentBimodesOnPS}(a)]. A different definition for orthogonality in the Hilbert space of square matrices is known as the Hilbert-Schmidt (HS) inner product, defined for two Hermitian matrices $\mathbf{A}$ and $\mathbf{B}$ as: $\mathrm{Tr}\{\mathbf{A}\mathbf{B}\}$, so that two matrices are `HS-orthogonal' \cite{Falkoff51JOSA,Fano54PR,Fano57RMP,Schwinger60PNAS,Hioe81PRL,Miller19AOP,Siewert22JPC} if:
\begin{equation}
\mathrm{Tr}\{\mathbf{A}\mathbf{B}\}=0.
\end{equation}
We adapt this definition for bimodes as follows: any two bimodes associated with the $2\times2$ coherence matrices $\mathbf{G}_{1}$ and $\mathbf{G}_{2}$ are HS-orthogonal when:
\begin{equation}\label{eq:HSorthogonality}
\mathrm{Tr}\{(\mathbf{G}_{1}-\tfrac{1}{2}\hat{\mathbb{I}}_{2})(\mathbf{G}_{2}-\tfrac{1}{2}\hat{\mathbb{I}}_{2})\}=0,
\end{equation}
where we subtract from each bimode the fixed term $\tfrac{1}{2}\hat{\mathbb{I}}_{2}$ that guarantees $\mathbf{G}_{1}$ and $\mathbf{G}_{2}$ are positive semi-definite. HS-orthogonality therefore implies that:
\begin{equation}\label{eq:HSorthogonality2}
\mathrm{Tr}\{(\mathbf{G}_{1}-\tfrac{1}{2}\hat{\mathbb{I}}_{2})(\mathbf{G}_{2}-\tfrac{1}{2}\hat{\mathbb{I}}_{2})\}=\mathrm{Tr}\{(\vec{s}_{1}\cdot\vec{\sigma})(\vec{s}_{2}\cdot\vec{\sigma})\}=\vec{s}_{1}\cdot\vec{s}_{2}=0.
\end{equation}
In other words, \textit{two bimodes are HS-orthogonal if their Stokes vectors are geometrically orthogonal in Stokes space} [Fig.~\ref{Fig:HSorthogonalBimodes}(b)]. A pair of bimodes cannot be both conventionally orthogonal \textit{and} HS-orthogonal; these two orthogonality conditions are mutually exclusive. Note that the coherence matrix $\mathbf{G}=\tfrac{1}{2}\hat{\mathbb{I}}_{2}$ (corresponding to an incoherent bimode) is trivially HS-orthogonal to all other bimodes.

\subsection{Contrast between conventional orthogonality and HS-orthogonality of bimodes}

Consider once again the vectors in Eq.~\ref{eq:CoherentBimodeExamples} written as coherence matrices, $\mathbf{G}_{j}=|E_{j}\rangle\langle E_{j}|$. The bimodes $\mathbf{G}_{1}$ and $\mathbf{G}_{2}$ are orthogonal, but $\mathrm{Tr}\left\{(\mathbf{G}_{1}-\tfrac{1}{2}\hat{\mathbb{I}}_{2})(\mathbf{G}_{2}-\tfrac{1}{2}\hat{\mathbb{I}}_{2})\right\}\neq0$, so they are \textit{not} HS-orthogonal. Similarly $\mathbf{G}_{3}$ and $\mathbf{G}_{4}$ are orthogonal bimodes that are \textit{not} HS-orthogonal; and similarly for the pair $\mathbf{G}_{5}$ and $\mathbf{G}_{6}$. By contrast, the bimodes $\mathbf{G}_{1}$ and $\mathbf{G}_{3}$ are indeed HS-orthogonal -- although they are of course \textit{not} orthogonal. Moreover, $\mathbf{G}_{1}$ is HS-orthogonal to $\mathbf{G}_{4}$, $\mathbf{G}_{5}$, and $\mathbf{G}_{6}$. In fact all the modes in this set that are not orthogonal are HS-orthogonal [Fig.~\ref{Fig:PartiallyCoherentBimodesOnPS}(b)].

A generic bimode $\mathbf{G}$ (Eq.~\ref{eq:GenericPartiallyCoherentBimode}) is associated with a family of bimodes $\mathbf{G}_{\perp}$ (Eq.~\ref{eq:GBimodeOrthogonal}) that are orthogonal to it. This family of bimodes $\mathbf{G}_{\perp}$ is spanned by varying the degree of coherence $D_{\perp}$ of $\mathbf{G}_{\perp}$, which occupies the line from the origin ($D_{\perp}=0$) to the surface of the coherent PS surface ($D_{\perp}=1$) on the other side of the origin from $\mathbf{G}$ [Fig.~\ref{Fig:HSorthogonalBimodes}(a)]. On the other hand, a generic bimode $\mathbf{G}$ is associated with an HS-orthogonal subspace corresponding to the entire circle area passing through the origin [Fig.~\ref{Fig:HSorthogonalBimodes}(b)]. The plane of the circle is perpendicular to the Stokes vector $\vec{s}$ of $\mathbf{G}$, and comprises all the points extending from the origin to the circle of radius unity at the intersection of this plane with the coherent PS surface. All points in this circle area represent the family of bimodes $\mathbf{G}_{\mathrm{HS}}$ that are HS-orthogonal to $\mathbf{G}$.

\subsection{Geometric representation of HS-orthogonality on the PS}

\begin{figure}[t!]
\centering
\includegraphics[width=8.8cm]{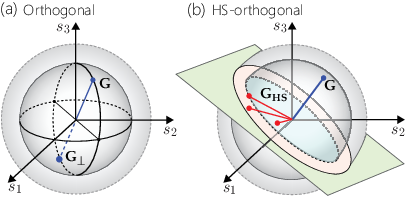}
\caption{Comparison of conventional orthogonality and HS-orthogonality. (a) Conventional orthogonality. A bimode $\mathbf{G}$ is associated with one conventionally orthogonal bimode $\mathbf{G}_{\perp}$ but whose degrees of coherence need not be equal. (b) HS-orthogonality. A bimode $\mathbf{G}$ is associated with an infinite number of HS-orthogonal bimodes $\mathbf{G}_{\mathrm{HS}}$, all lying in a plane that passes through the origin and is geometrically orthogonal to $\mathbf{G}$ in Stokes space. The bimodes $\mathbf{G}_{\mathrm{HS}}$ in the HS-orthogonal subspace to $\mathbf{G}$ need not have the same degree of coherence, and thus occupy the full circle area delimited by the coherent PS.}
\label{Fig:HSorthogonalBimodes}
\end{figure}

The 2D HS-orthogonal subspace to $\mathbf{G}$ in Fig.~\ref{Fig:HSorthogonalBimodes}(b) can be spanned by two linearly independent bimodes. A convenient selection makes use of two particular bimodes that we proceed to delineate. We start with a bimode $\mathbf{G}_{1}$ of interest,
\begin{equation}\label{eq:G1}
\mathbf{G}_{1}=\frac{1}{2}\left(\begin{array}{cc}1+D_{1}\cos\theta_{\mathrm{o}}&e^{-i\varphi_{\mathrm{o}}}D_{1}\sin\theta_{\mathrm{o}}\\e^{i\varphi_{\mathrm{o}}}D_{1}\sin\theta_{\mathrm{o}}&1-D_{1}\cos\theta_{\mathrm{o}}\end{array}\right),
\end{equation}
and consider a bimode $\mathbf{G}_{2}$ in the HS-orthogonal subspace to $\mathbf{G}_{1}$:
\begin{equation}
\mathbf{G}_{2}=\frac{1}{2}\left(\begin{array}{cc}1+D_{2}\cos\theta&e^{-i\varphi}D_{2}\sin\theta\\e^{i\varphi}D_{2}\sin\theta&1-D_{2}\cos\theta\end{array}\right),
\end{equation}
where $\mathbf{G}_{1}$ and $\mathbf{G}_{2}$ have different degrees of coherence $D_{1}$ and $D_{2}$, respectively. HS-orthogonality (Eq.~\ref{eq:HSorthogonality2}) implies that:
\begin{equation}\label{eq:ConditionForHSorthogonality}
\cos\theta\cos\theta_{\mathrm{o}}+\sin\theta\sin\theta_{\mathrm{o}}\cos(\varphi-\varphi_{\mathrm{o}})=0.
\end{equation}
Two features can be immediately noted in this HS-orthogonality condition: (1) it is symmetric with respect to exchanging the angular parameters $(\theta_{\mathrm{o}},\varphi_{\mathrm{o}})$ of $\mathbf{G}_{1}$ and $(\theta,\varphi)$ for $\mathbf{G}_{2}$; and (2) it is independent of both $D_{1}$ and $D_{2}$.

\begin{figure}[t!]
\centering
\includegraphics[width=8.8cm]{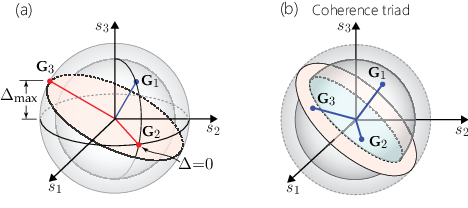}
\caption{(a) The bimode $\mathbf{G}_{1}$ is given in Eq.~\ref{eq:G1}, $\mathbf{G}_{2}$ in Eq.~\ref{eq:G2}, and $\mathbf{G}_{3}$ in Eq.~\ref{eq:G3}. (b) A generic coherence triad is any set of three HS-orthogonal bimodes.}
\label{Fig:CoherenceTriad}
\end{figure}

We vary $\mathbf{G}_{2}$ to span the HS-orthogonal subspace to $\mathbf{G}_{1}$. The HS-orthogonality condition in Eq.~\ref{eq:ConditionForHSorthogonality} provides a parametric relationship between the angles $(\theta,\varphi)$ of a bimode $\mathbf{G}_{2}$ in the HS-orthogonal subspace and $(\theta_{\mathrm{o}},\varphi_{\mathrm{o}})$ for $\mathbf{G}_{1}$. Two special cases emerge with respect to the differentia $\Delta$ of $\mathbf{G}_{2}$.
\begin{enumerate}
\item The plane associated with the HS-orthogonal subspace intersects with the horizontal equator circle on the PS in two points: $(\theta,\varphi)=(\tfrac{\pi}{2},\varphi_{\mathrm{o}}+\tfrac{\pi}{2})$ and $(-\tfrac{\pi}{2},\varphi_{\mathrm{o}}+\tfrac{\pi}{2})$. Because they lie on the equator, they are \textit{symmetrized} bimodes in the HS-orthogonal subspace (yielding a \text{null} in the differentia) [Fig.~\ref{Fig:CoherenceTriad}(a)]. The bimode $\mathbf{G}_{2}$ associated with $(\theta,\varphi)=(\tfrac{\pi}{2},\varphi_{\mathrm{o}}+\tfrac{\pi}{2})$ is:
\begin{equation}\label{eq:G2}
\mathbf{G}_{2}=\frac{1}{2}\left(\begin{array}{cc}
1&-iD_{2}e^{-i\varphi_{\mathrm{o}}}\\iD_{2}e^{i\varphi_{\mathrm{o}}}&1
\end{array}\right),
\end{equation}
The other solution $(\theta,\varphi)=(-\tfrac{\pi}{2},\varphi_{\mathrm{o}}+\tfrac{\pi}{2})$ yields a bimode $\mathbf{G}_{2\perp}$ that is orthogonal to $\mathbf{G}_{2}$ and HS-orthogonal to $\mathbf{G}_{1}$.
\item The second special case is with regards to bimodes in the HS-orthogonal subspace that yield extrema in the differentia (the largest and smallest heights or $s_{3}$), whereupon $(\theta,\varphi)=(\theta_{\mathrm{o}}-\tfrac{\pi}{2},\varphi_{\mathrm{o}})$ and $(\theta_{\mathrm{o}}+\tfrac{\pi}{2},\varphi_{\mathrm{o}})$ [Fig.~\ref{Fig:CoherenceTriad}(a)]. To distinguish this bimode from $\mathbf{G}_{2}$, we denote it $\mathbf{G}_{3}$:
\begin{equation}\label{eq:G3}
\mathbf{G}_{3}=\frac{1}{2}\left(\begin{array}{cc}
1+D_{3}\sin\theta_{\mathrm{o}}&-D_{3}e^{-i\varphi_{\mathrm{o}}}\cos\theta_{\mathrm{o}}\\
-D_{3}e^{i\varphi_{\mathrm{o}}}\cos\theta_{\mathrm{o}}&1-D_{3}\sin\theta_{\mathrm{o}}
\end{array}\right),
\end{equation}
which is associated with $(\theta,\varphi)=(\theta_{\mathrm{o}}-\tfrac{\pi}{2},\varphi_{\mathrm{o}})$. The other set of angles $(\theta,\varphi)=(\theta_{\mathrm{o}}+\tfrac{\pi}{2},\varphi_{\mathrm{o}})$ yields a bimode $\mathbf{G}_{3\perp}$ that is orthogonal to $\mathbf{G}_{3}$ but still HS-orthogonal to $\mathbf{G}_{1}$. 
\end{enumerate}
In other words, $\mathbf{G}_{2}$ is the bimode having zero-height along the $s_{3}$-axis in Stokes space (and similarly for $\mathbf{G}_{2\perp}$), whereas $\mathbf{G}_{3}$ is the bimode having maximum height along the $s_{3}$-axis for all bimodes of the same degree of coherence as $\mathbf{G}_{1}$ ($\mathbf{G}_{3\perp}$ has the minimum height); see Fig.~\ref{Fig:CoherenceTriad}(a). One can consider any other pair of non-collinear vectors in the HS-orthogonal subspace to $\mathbf{G}_{1}$ as a basis, but $\mathbf{G}_{2}$ and $\mathbf{G}_{3}$ are particularly convenient.

Note that the three bimodes $\mathbf{G}_{1}$, $\mathbf{G}_{2}$, and $\mathbf{G}_{3}$ (with $\mathbf{G}_{2}$ and $\mathbf{G}_{3}$ HS-orthogonal to $\mathbf{G}_{1}$) are now all parameterized by the same angular parameters $(\theta_{\mathrm{o}},\varphi_{\mathrm{o}})$ but are differently structured.

\subsection{Coherence triad of bimodes}

We examine here the structure of the bimodes $\mathbf{G}_{1}$, $\mathbf{G}_{2}$, and $\mathbf{G}_{3}$ more closely. As derived above, the bimodes $\mathbf{G}_{2}$ and $\mathbf{G}_{3}$ are HS-orthogonal to the fixed bimode $\mathbf{G}_{1}$. Moreover, it is straightforward to confirm that $\mathbf{G}_{2}$ and $\mathbf{G}_{3}$, lying in the HS-orthogonal subspace to $\mathbf{G}_{1}$, are themselves HS-orthogonal to each other, and thus serve as a basis for the HS-orthogonal subspace of $\mathbf{G}_{1}$. The three bimodes $\mathbf{G}_{1}$, $\mathbf{G}_{2}$, and $\mathbf{G}_{3}$ form what we call a \textit{coherence triad} of bimodes: three partially coherent bimodes that are HS-orthogonal to each other [Fig.~\ref{Fig:CoherenceTriad}(b)].

Consider the relationship between the three unitaries $\hat{V}_{1}$, $\hat{V}_{2}$, and $\hat{V}_{3}$ that diagonalize each bimode in this coherence triad: $\mathbf{G}_{1}$ (Eq.~\ref{eq:G1}), $\mathbf{G}_{2}$ (Eq.~\ref{eq:G2}), and $\mathbf{G}_{3}$ (Eq.~\ref{eq:G3}), respectively. Each bimode can be written in terms of a unitary transformation of a diagonal bimode, $\mathbf{G}_{j}=\hat{U}_{j}\mathbf{G}_{j}^{\mathrm{D}}\hat{U}_{j}^{\dagger}$, $j=1,2,3$, where $\mathbf{G}_{j}^{\mathrm{D}}=\tfrac{1}{2}\left(\!\!\begin{array}{cc}1+D_{j}&0\\0&1-D_{j}\end{array}\!\!\right)$, $D_{j}$ is the bimode degree of coherence, and the unitaries $\hat{U}_{j}$ are given by:
\begin{eqnarray}
\hat{U}_{1}&=&\hat{U}(\theta_{\mathrm{o}},\varphi_{\mathrm{o}})=\left(\!\!\begin{array}{cc}
\cos\tfrac{\theta_{\mathrm{o}}}{2}&-e^{-i\varphi_{\mathrm{o}}}\sin\tfrac{\theta_{\mathrm{o}}}{2}\\e^{i\varphi_{\mathrm{o}}}\sin\tfrac{\theta_{\mathrm{o}}}{2}&\cos\tfrac{\theta_{\mathrm{o}}}{2}
\end{array}\!\!\right),\nonumber\\
\hat{U}_{2}&=&\hat{U}(\tfrac{\pi}{2},\varphi_{\mathrm{o}}+\tfrac{\pi}{2})=\frac{1}{\sqrt{2}}\left(\!\!\begin{array}{cc}
1&ie^{-i\varphi_{\mathrm{o}}}\\ie^{i\varphi_{\mathrm{o}}}&1
\end{array}\!\!\right),\nonumber\\
\hat{U}_{3}&=&\hat{U}(\theta_{\mathrm{o}}',\varphi_{\mathrm{o}})\!=\!\left(\!\!\!\begin{array}{cc}
\cos\tfrac{\theta_{\mathrm{o}}'}{2}&-e^{-i\varphi_{\mathrm{o}}}\sin\tfrac{\theta_{\mathrm{o}}'}{2}\\
e^{i\varphi_{\mathrm{o}}}\sin\tfrac{\theta_{\mathrm{o}}'}{2}&\cos\tfrac{\theta_{\mathrm{o}}'}{2}
\end{array}\!\!\!\right)\!,
\end{eqnarray}
where $\theta_{\mathrm{o}}'=\theta_{\mathrm{o}}-\tfrac{\pi}{2}$; note that $\hat{U}_{2}$ is independent of $\theta_{\mathrm{o}}$. Because the unitary that diagonalizes a bimode also maximizes the differentia, therefore $\hat{V}_{1}=\hat{U}_{1}^{\dagger}$ diagonalizes the bimode $\mathbf{G}_{1}\rightarrow\hat{V}_{1}\mathbf{G}_{1}\hat{V}_{1}^{\dagger}=\mathbf{G}_{1}^{\mathrm{D}}$ so that $\Delta_{1}\rightarrow\Delta_{1,\mathrm{max}}=D_{1}$; and similarly for $\hat{V}_{2}=\hat{U}_{2}^{\dagger}$ and $\hat{V}_{3}=\hat{U}_{3}^{\dagger}$ with respect to $\mathbf{G}_{2}$ and $\mathbf{G}_{3}$, respectively.

The unique aspect of a coherence triad is the following: the unitary that \textit{diagonalizes} any bimode in the coherence triad simultaneously \textit{symmetrizes} the other two bimodes. For example, whereas $\hat{V}_{1}$ diagonalizes $\mathbf{G}_{1}$, it symmetrizes $\mathbf{G}_{2}$ and $\mathbf{G}_{3}$. Similarly, $\hat{V}_{2}$ diagonalizes $\mathbf{G}_{2}$ while symmetrizing $\mathbf{G}_{1}$ and $\mathbf{G}_{3}$, and $\hat{V}_{3}$ diagonalizes $\mathbf{G}_{3}$ while symmetrizing $\mathbf{G}_{1}$ and $\mathbf{G}_{2}$.

Because this procedure is cyclic, we explicitly treat one case. Consider the unitary $\hat{V}_{3}$ that diagonalizes the bimode $\mathbf{G}_{3}\rightarrow\hat{V}_{3}\mathbf{G}_{3}\hat{V}_{3}^{\dagger}=\mathbf{G}_{3}^{\mathrm{D}}$, while transforming $\mathbf{G}_{1}\rightarrow\hat{V}_{3}\mathbf{G}_{1}\hat{V}_{3}^{\dagger}=\hat{W}_{1}\mathbf{G}_{1}^{\mathrm{D}}\hat{W}_{1}^{\dagger}$ and $\mathbf{G}_{2}$ is transformed as $\mathbf{G}_{2}\rightarrow\hat{V}_{3}\mathbf{G}_{2}\hat{V}_{3}^{\dagger}=\hat{W}_{2}\mathbf{G}_{2}^{\mathrm{D}}\hat{W}_{2}^{\dagger}$, where $\hat{W}_{1}=\hat{V}_{3}\hat{U}_{1}$ and $\hat{W}_{2}=\hat{V}_{3}\hat{U}_{2}$ are given by:
\begin{eqnarray}
\hat{W}_{1}&=&\frac{1}{\sqrt{2}}\left(\begin{array}{cc}
1&-e^{-i\varphi_{\mathrm{o}}}\\e^{i\varphi_{\mathrm{o}}}&1
\end{array}\right),\nonumber\\
\hat{W}_{2}&=&\frac{1}{\sqrt{2}}\left(\begin{array}{cc}
e^{i\left(\tfrac{\theta_{\mathrm{o}}}{2}-\tfrac{\pi}{4}\right)}&
ie^{-i\left(\varphi_{\mathrm{o}}+\tfrac{\theta_{\mathrm{o}}}{2}-\tfrac{\pi}{4}\right)}\\
ie^{i\left(\varphi_{\mathrm{o}}+\tfrac{\theta_{\mathrm{o}}}{2}-\tfrac{\pi}{4}\right)}&
e^{-i\left(\tfrac{\theta_{\mathrm{o}}}{2}-\tfrac{\pi}{4}\right)}
\end{array}\right).
\end{eqnarray}
Note that $\hat{W}_{1}$ and $\hat{W}_{2}$ symmetrize $\mathbf{G}_{1}^{\mathrm{D}}$ and $\mathbf{G}_{2}^{\mathrm{D}}$, respectively:
\begin{eqnarray}
\mathbf{G}_{1}\rightarrow\hat{W}_{1}\mathbf{G}_{1}^{\mathrm{D}}\hat{W}_{1}^{\dagger}&=&\frac{1}{2}\left(\!\!\begin{array}{cc}
1&D_{1}e^{-i\varphi_{\mathrm{o}}}\\D_{1}e^{i\varphi_{\mathrm{o}}}&1
\end{array}\!\!\right),\nonumber\\
\mathbf{G}_{2}\rightarrow\hat{W}_{2}\mathbf{G}_{2}^{\mathrm{D}}\hat{W}_{2}^{\dagger}&=&\frac{1}{2}\left(\!\!\begin{array}{cc}
1&-iD_{2}e^{-i\varphi_{\mathrm{o}}}\\iD_{2}e^{i\varphi_{\mathrm{o}}}&1
\end{array}\!\!\right).
\end{eqnarray}

In summary, when considering a coherence triad, the unitary that diagonalizes one bimode of the triad (thus maximizing its differentia) simultaneously symmetrizes the other two members of the triad (thus eliminating their differentias). We proceed to show that this unique feature of any coherence triad of bimodes is the underlying rationale for S-Comm.

\section{Physically separating contributions from Hilbert-Schmidt orthogonal bimodes}

\subsection{Separation of conventionally orthogonal modes and its connection to multiplexing in optical communications}

\begin{figure}[t!]
\centering
\includegraphics[width=7.5cm]{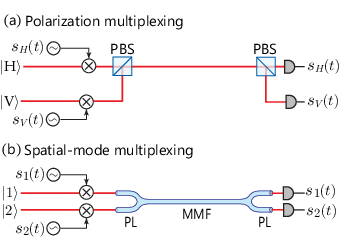}
\caption{Conventional multiplexing using orthogonal modes for optical communications. (a) Polarization multiplexing. (b) Spatial-mode multiplexing. PL: Photonic lantern; MMF: multimode fiber.}
\label{Fig:ConventionalMultiplexing}
\end{figure}

Orthogonal optical modes associated with any physical degree-of-freedom (DoF) of the optical field are useful in optical communications because they can be combined (multiplexed) at the transmitter into an optical communications channel and then uniquely separated (demultiplexed) at a receiver. For example, one may modulate horizontal and vertical polarization modes with two independent data streams before combining them at a polarizing beam splitter (PBS) into a single spatial mode. At the receiver end, a second PBS uniquely separates the two polarization modes into distinct spatial paths to retrieve the data streams [Fig.~\ref{Fig:ConventionalMultiplexing}(a)]. Similarly, different wavelengths can be combined and subsequently separated via spectral filtering devices, which is the basis for wavelength division multiplexing (WDM) \cite{Brackett90IEEEJSAC,Agrawal21Book}. More recently, spatial-mode multiplexing in multimode fibers or in free-space links have received significant attention \cite{Winzer13chapter,Richardson13NP,Li14AOP,Willner15AOP}. Each data stream modulates a spatial mode selected from an orthogonal basis before the modes are multiplexed into the optical channel; e.g., a photonic lantern combining fields from single-mode fibers to a multimode-fiber \cite{LeonSaval10OE,Davenport21OME}, a log-polar transformation converting between Cartesian and polar coordinate systems to multiplex OAM modes \cite{Bryngdahl74JOSA,Berkhout10PRL}, or more generally a multi-plane light converter (MPLC) to convert between arbitrary spatial bases \cite{Martinez-Becerril24OE}. See Fig.~\ref{Fig:ConventionalMultiplexing}(b) for the case of $N_{\mathrm{f}}=2$ spatial modes. Common to all of these scenarios is a key feature: the modes associated with any DoF are \textit{conventionally orthogonal}. Therefore, an $N_{\mathrm{f}}$-dimensional DoF generally multiplexes $\mathcal{O}(N_{\mathrm{f}})$ data streams.

\subsection{Stokes multiplexing for dense optical communications}

The remaining DoF of light that has not been exploited for multiplexing in optical communications is that of optical coherence. The coherence matrix for a partially coherent field spanned by $N_{\mathrm{f}}$~orthogonal modes is described by an $N_{\mathrm{f}}\times N_{\mathrm{f}}$ Hermitian coherence matrix that requires $N_{\mathrm{D}}=N_{\mathrm{f}}^{2}-1$ real parameters for its unique identification; e.g., the modal SPs. If each SP is modulated by a data stream, then the partially coherent field multiplexes $N_{\mathrm{D}}$ data streams rather than $N_{\mathrm{f}}$ in the same $N_{\mathrm{f}}$ conventionally orthogonal modes. However, this necessitates a device that uniquely separates $\sim N_{\mathrm{f}}^{2}$ optical signals supported by $N_{\mathrm{f}}$ modes. This can be done only if these signals are themselves encoded in field configurations that are orthogonal in some sense. The notion of HS-orthogonality described above offers a route to achieve this goal by encoding the information in $N_{\mathrm{D}}$ HS-orthogonal modes. For $N_{\mathrm{f}}=2$, this entails encoding data streams into $N_{\mathrm{D}}=3$ HS-orthogonal bimodes and then exploiting their HS-orthogonality to separate their contributions to the total field at the receiver. We now examine this case and then return to $N_{\mathrm{f}}>2$ in the next Section.

\subsection{Utilizing a coherence triad of bimodes for Stokes multiplexing}

\subsubsection{Formulating the question}

We consider bimodes $\mathbf{G}_{1}$, $\mathbf{G}_{2}$, and $\mathbf{G}_{3}$ and pose two questions:
\begin{enumerate}
\item
What are the conditions that allow us to superpose the three bimodes and produce a field described by their linear sum:
\begin{equation}\label{eq:SumOf3Bimodes}
\mathbf{G}=a_{1}\mathbf{G}_{1}+a_{2}\mathbf{G}_{2}+a_{3}\mathbf{G}_{3},
\end{equation}
where $a_{1}$, $a_{2}$, and $a_{3}$ are real, positive, and $a_{1}+a_{2}+a_{3}=1$?
\item Once the bimode $\mathbf{G}$ in Eq.~\ref{eq:SumOf3Bimodes} is formed, can we uniquely extract contributions from the three bimodes $\mathbf{G}_{1}$, $\mathbf{G}_{2}$, and $\mathbf{G}_{3}$ without crosstalk?
\end{enumerate}

If the conditions undergirding the two questions are identified, then we can devise a scheme for multiplexing (question~1) and demultiplexing (question~2) three independent data streams in two modes. An added constraint that is typically necessary for optical communications is that the system that separates the contributions from the three bimodes must be \textit{fixed}, and not require multiple steps for the task to be carried out. Satisfying this constraint allows us to perform the task for each bit without any changes in the system during the bit or from bit to bit.

\subsubsection{Superposing uncorrelated bimodes}

We address here question~1 from above. When superposing two coherent bimodes, we simply add their field vectors $|E_{1}\rangle$ and $|E_{2}\rangle$. However, when the fields are partially coherent, we cannot simply add their coherence matrices $\mathbf{G}_{1}$ and $\mathbf{G}_{2}$ -- unless they are \textit{mutually uncorrelated} \cite{Abouraddy26OL,Abouraddy26JOSAA1}. Otherwise, the correlations between the two fields must also be incorporated into the resulting coherence matrix. Therefore, the linear sum in Eq.~\ref{eq:SumOf3Bimodes} is valid when superposing bimodes $\mathbf{G}_{1}$, $\mathbf{G}_{2}$, and $\mathbf{G}_{3}$ \textit{only when the three bimodes are mutually uncorrelated}. At this stage, the bimodes need not be HS-orthogonal.

\subsubsection{Separation of bimodal contributions}

We now have the total coherence matrix of the field taking the form of the linear sum in Eq.~\ref{eq:SumOf3Bimodes} of the three bimodes. We assume that some parameter in each bimode is temporally modulated before they are superposed. Can these modulated parameters be retrieved from the total field without cross-talk? Of course, a system that delineates contributions from conventionally orthogonal modes [Fig.~\ref{Fig:ConventionalMultiplexing}] will not suffice. Instead, we assume that besides being mutually uncorrelated, the three bimodes form a coherence triad; i.e., they are HS-orthogonal to each other. We thus aim to construct a system that delineates contributions from HS-orthogonal, mutually uncorrelated field configurations.

Consider when the bimode $\mathbf{G}$ (Eq.~\ref{eq:SumOf3Bimodes}) traverses the unitary $\hat{V}_{1}$ that diagonalizes the bimode $\mathbf{G}_{1}$, then $\mathbf{G}^{(1)}=\hat{V}_{1}\mathbf{G}\hat{V}_{1}^{\dagger}=a_{1}\mathbf{G}_{1}^{(1)}+a_{2}\mathbf{G}_{2}^{(1)}+a_{3}\mathbf{G}_{3}^{(1)}$, where $\mathbf{G}_{j}^{(1)}=\hat{V}_{1}\mathbf{G}_{j}\hat{V}_{1}^{\dagger}$. As explained above, $\hat{V}_{1}$ diagonalizes $\mathbf{G}_{1}$ and simultaneously symmetrizes $\mathbf{G}_{2}$ and $\mathbf{G}_{3}$. Therefore, $\mathbf{G}_{1}^{(1)}=\mathbf{G}_{1}^{\mathrm{D}}$ is oriented in Stokes space along the $s_{3}$-axis, whereas the HS-orthogonal bimodes $\mathbf{G}_{2}\rightarrow\mathbf{G}_{2}^{(1)}$ and $\mathbf{G}_{3}\rightarrow\mathbf{G}_{3}^{(1)}$ are moved to the equator plane by $\hat{V}_{1}$. Directing $\mathbf{G}^{(1)}$ to a differential detection system yields the differentia:
\begin{equation}
\Delta_{1}=\Delta\left(\mathbf{G}^{(1)}\right)=a_{1}\Delta\left(\mathbf{G}_{1}^{(1)}\right)+a_{2}\Delta\left(\mathbf{G}_{2}^{(1)}\right)+a_{3}\Delta\left(\mathbf{G}_{3}^{(1)}\right),
\end{equation}
due to the linearity of differential detection with respect to coherence matrices. Because $\mathbf{G}_{1}^{(1)}$ is diagonalized whereas $\mathbf{G}_{2}^{(1)}$ and $\mathbf{G}_{2}^{(1)}$ are symmetrized, then $\Delta\left(\mathbf{G}_{1}^{(1)}\right)=D_{1}$ and $\Delta\left(\mathbf{G}_{2}^{(1)}\right)=\Delta\left(\mathbf{G}_{3}^{(1)}\right)=0$, whereupon:
\begin{equation}
\Delta_{1}=\Delta(\mathbf{G}^{(1)})=a_{1}D_{1}.
\end{equation}
Similarly, the unitary $\hat{V}_{2}$ yields the bimode $\mathbf{G}^{(2)}=\hat{V}_{2}\mathbf{G}\hat{V}_{2}^{\dagger}$ whose differentia is $\Delta_{2}=\Delta\left(\mathbf{G}^{(2)}\right)=a_{2}D_{2}$. Finally, the unitary $\hat{V}_{3}$ yields $\mathbf{G}^{(3)}=\hat{V}_{3}\mathbf{G}\hat{V}_{3}^{\dagger}$ whose differentia is $\Delta_{3}=\Delta\left(\mathbf{G}^{(3)}\right)=a_{3}D_{3}$. In other words, each of the unitaries $\hat{V}_{1}$, $\hat{V}_{2}$, and $\hat{V}_{3}$ yields a weighted degree of coherence for a single constituent bimode of the three bimodes superposed in $\mathbf{G}$, which is enabled by the HS-orthogonality of the coherence triad.

\subsection{Utilizing HS-orthogonal bimodes in Stokes multiplexing}

\begin{figure}[t!]
\centering
\includegraphics[width=8.8cm]{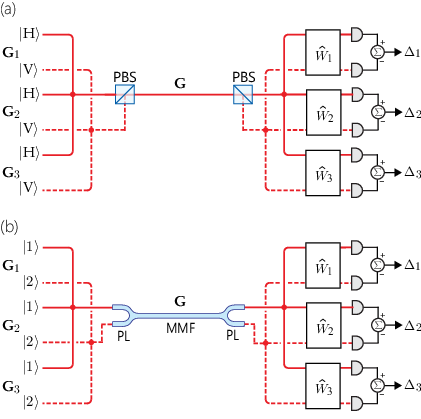}
\caption{S-Comm using HS-orthogonal bimodes. (a) Three HS-orthogonal bimodes $\mathbf{G}_{1}$, $\mathbf{G}_{2}$, and $\mathbf{G}_{3}$ in polarization space, where the modes $|\mathrm{H}\rangle$ and $|\mathrm{V}\rangle$ are multiplexed by a PBS into the coherence matrix $\mathbf{G}$. At the receiver, three copies of $\mathbf{G}$ are prepared, each traversing a unitary $\hat{W}_{j}$, $j=1,2,3$, after which the differentia $\Delta_{j}$ is determined. (b) Same as (a) for a pair of spatial modes $|1\rangle$ and $|2\rangle$.}
\label{Fig:StokesMultiplexing}
\end{figure}

The optical system depicted in Fig.~\ref{Fig:StokesMultiplexing} illustrates how HS-orthogonality helps increase the channel density in bimodal ($N_{\mathrm{f}}=2$) optical communications, whether exploiting the polarization DoF spanned by the modes $|\mathrm{H}\rangle$ and $|\mathrm{V}\rangle$ [Fig.~\ref{Fig:StokesMultiplexing}(a)], or a spatial DoF spanned by two spatial modes $|1\rangle$ and $|2\rangle$ [Fig.~\ref{Fig:StokesMultiplexing}(b)]. Either of these DoFs multiplexes two data streams when relying on conventional orthogonality [Fig.~\ref{Fig:ConventionalMultiplexing}], or three data streams when relying instead on HS-orthogonality [Fig.~\ref{Fig:StokesMultiplexing}].

We make use of a coherence triad for multiplexing. At the transmitter, we prepare three mutually uncorrelated, HS-orthogonal bimodes having the structure of this coherence triad $\mathbf{G}_{1}$, $\mathbf{G}_{2}$, and $\mathbf{G}_{3}$. We temporally modulate the quantity $a_{j}D_{j}$ for each of these bimodes to encode a data stream, $a_{j}D_{j}\rightarrow a_{j}(t)D_{j}(t)$, whereupon the three bimodes $\mathbf{G}_{j}(t)$, $j=1,2,3$, are now time-dependent. Combining the coherence triad (Eq.~\ref{eq:SumOf3Bimodes}) yields a time-dependent bimode $\mathbf{G}(t)$. We need modulate only one factor, either $a_{j}$ (corresponding to on-off-keying of the bimode $\mathbf{G}_{j}$) or the degree coherence $D_{j}$. The former approach leads to variable power per bit, whereas the latter leads to a fixed power per bit \cite{Abouraddy26JOSAA1}.

The two underlying modes $|1\rangle$ and $|2\rangle$ of the selected DoF are multiplexed into the optical channel and subsequently demultiplexed as usual at the receiver. The received bimode is split into three identical copies directed to the unitaries $\hat{W}_{1}$, $\hat{W}_{2}$, and $\hat{W}_{3}$, where $\hat{W}_{3}=\hat{V}_{3}$, $\hat{W}_{1}=\hat{V}_{3}\hat{U}_{1}$, and $\hat{W}_{2}=\hat{V}_{3}\hat{U}_{2}$. This is followed by differential detection to obtain the differentia $\Delta_{j}=a_{j}D_{j}$, $j=1,2,3$. The time-modulated quantities are isolated from each other without crosstalk, and the data streams are retrieved. This completes the S-Comm protocol. 

\subsection{Simplification}

The bimodal S-Comm system can be simplified by taking one of the coherence triad of bimodes to be diagonal. For convenience, we take the bimode $\mathbf{G}_{3}$ to be diagonal: $\mathbf{G}_{3}=\mathbf{G}_{3}^{\mathrm{D}}=\tfrac{1}{2}\left(\!\!\begin{array}{cc}1+D_{3}&0\\0&1-D_{3}\end{array}\!\!\right)$, corresponding to setting $\theta_{\mathrm{o}}=\tfrac{\pi}{2}$ in Eq.~\ref{eq:G3}, so that $\hat{U}_{3}=\hat{\mathbb{I}}_{2}$ (and $\hat{W}_{3}=\hat{V}_{3}=\hat{\mathbb{I}}_{2}$), whereas the unitaries $\hat{U}_{1}$ and $\hat{U}_{2}$ (where $\mathbf{G}_{1}=\hat{U}_{1}\mathbf{G}_{1}^{\mathrm{D}}\hat{U}_{1}^{\dagger}$ and $\mathbf{G}_{2}=\hat{U}_{2}\mathbf{G}_{2}^{\mathrm{D}}\hat{U}_{2}^{\dagger}$) are now simplified to:
\begin{equation}
\hat{U}_{1}=\frac{1}{\sqrt{2}}\left(\begin{array}{cc}1&-e^{-i\varphi_{\mathrm{o}}}\\e^{i\varphi_{\mathrm{o}}}&1\end{array}\right),\;
\hat{U}_{2}=\frac{1}{\sqrt{2}}\left(\begin{array}{cc}1&ie^{-i\varphi_{\mathrm{o}}}\\ie^{i\varphi_{\mathrm{o}}}&1\end{array}\right).
\end{equation}

We can thus eliminate the unitary $\hat{W}_{3}$ from the systems depicted in Fig.~\ref{Fig:StokesMultiplexing}(a,b), $\hat{W}_{3}=\hat{\mathbb{I}}_{2}$, and directly send one copy of the bimode $\mathbf{G}$ to differential detection, while the other two copies traverse $\hat{W}_{1}=\hat{V}_{1}=\hat{U}_{1}^{\dagger}$ and $\hat{W}_{2}=\hat{V}_{2}=\hat{U}_{2}^{\dagger}$. The parameter $\varphi_{\mathrm{o}}$ remains free, and we set it to zero for simplicity, yielding:
\begin{equation}\label{eq:U1U2}
\hat{U}_{1}=\frac{1}{\sqrt{2}}\left(\begin{array}{cc}1&-1\\1&1\end{array}\right),\;
\hat{U}_{2}=\frac{1}{\sqrt{2}}\left(\begin{array}{cc}1&i\\i&1\end{array}\right).
\end{equation}

Whereas this selection $(\theta_{\mathrm{o}},\varphi_{\mathrm{o}})=(\tfrac{\pi}{2},0)$ renders $\mathbf{G}_{3}$ diagonal, it renders $\mathbf{G}_{1}$ and $\mathbf{G}_{2}$ in the following simple forms:
\begin{equation}\label{eq:SimplifiedG1G2}
\mathbf{G}_{1}=\frac{1}{2}\left(\begin{array}{cc}1&D_{1}\\D_{1}&1\end{array}\right),\;
\mathbf{G}_{2}=\frac{1}{2}\left(\begin{array}{cc}1&-iD_{2}\\iD_{2}&1\end{array}\right).
\end{equation}
The combined bimode $\mathbf{G}$ (Eq.~\ref{eq:SumOf3Bimodes}) is thus:
\begin{equation}\label{eq:CombinedBimode}
\mathbf{G}=\frac{1}{6}\left(\begin{array}{cc}
3+a_{3}D_{3}&a_{1}D_{1}-ia_{2}D_{2}\\
a_{1}D_{1}+ia_{2}D_{2}&3-a_{3}D_{3}
\end{array}\right),
\end{equation}
which takes the form of the expansion in Eq.~\ref{eq:SPs} in terms of SPs, with $s_{j}=a_{j}D_{j}$, except for the different scaling factor \cite{Abouraddy26JOSAA1}.

\subsection{Relationship to the Stokes parameters}

\begin{figure}[t!]
\centering
\includegraphics[width=8.8cm]{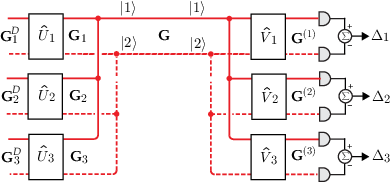}
\caption{The bimodal S-Comm system using the simplified unitaries. We prepare three diagonal, mutually uncorrelated bimodes $\mathbf{G}_{j}^{\mathrm{D}}$, $j=1,2,3$, each of which traverses a unitary $\hat{U}_{j}$ to yield $\mathbf{G}_{j}=\hat{U}_{j}\mathbf{G}_{j}^{\mathrm{D}}\hat{U}_{j}^{\dagger}$, where $\hat{U}_{3}=\hat{\mathbb{I}}_{2}$, and $\hat{U}_{1}$ and $\hat{U}_{2}$ are given in Eq.~\ref{eq:U1U2}. The bimodes $\mathbf{G}_{j}$ form a coherence triad, and are superposed to form the bimodal field $\mathbf{G}=\sum_{j=1}^{3}a_{j}\mathbf{G}_{j}$ (Eq.~\ref{eq:CombinedBimode}) sent across the optical channel. At the receiver, three copies of $\mathbf{G}$ are formed, each sent to a unitary $\hat{V}_{j}=\hat{U}_{j}^{\dagger}$, to produce the bimodes $\mathbf{G}\rightarrow\mathbf{G}^{(j)}=\hat{V}_{j}\mathbf{G}\hat{V}_{j}^{\dagger}$ followed by differential detection to obtain the differentias $\Delta_{j}$.}
\label{Fig:ModifiedStokesMultiplexing}
\end{figure}

The process of differential detection alongside HS-orthogonality that enable S-Comm are related to the SPs. In differential detection, the differentia is $\Delta=G_{11}-G_{22}$, which is nothing but $\Delta=\mathrm{Tr}\{\hat{\sigma}_{3}\mathbf{G}\}=s_{3}$. The other two SPs are defined as the projections $s_{1}=\mathrm{Tr}\{\hat{\sigma}_{1}\mathbf{G}\}$ and $s_{2}=\mathrm{Tr}\{\hat{\sigma}_{2}\mathbf{G}\}$. However, the Pauli matrices themselves are related to each other via unitaries; in fact, $\hat{\sigma}_{1}=\hat{U}_{1}\hat{\sigma}_{3}\hat{U}_{1}^{\dagger}$ and $\hat{\sigma}_{2}=\hat{U}_{2}\hat{\sigma}_{3}\hat{U}_{2}^{\dagger}$, with $\hat{U}_{1}=\tfrac{1}{\sqrt{2}}\left(\!\!\!\begin{array}{cc}1&-1\\1&1\end{array}\!\!\!\right)$ and $\hat{U}_{2}=\tfrac{1}{\sqrt{2}}\left(\!\!\!\begin{array}{cc}1&i\\i&1\end{array}\!\!\!\right)$, which are the Clifford unitaries that convert Pauli matrices into each other. Consequently, $s_{1}=\mathrm{Tr}\{\hat{\sigma}_{1}\mathbf{G}\}=\mathrm{Tr}\{\hat{U}_{1}\hat{\sigma}_{3}\hat{U}_{1}^{\dagger}\mathbf{G}\}=\mathrm{Tr}\{\hat{\sigma}_{3}\hat{V}_{1}\mathbf{G}\hat{V}_{1}^{\dagger}\}$ and similarly $s_{2}=\mathrm{Tr}\{\hat{\sigma}_{2}\mathbf{G}\}=\mathrm{Tr}\{\hat{U}_{2}\hat{\sigma}_{3}\hat{U}_{2}^{\dagger}\mathbf{G}\}=\mathrm{Tr}\{\hat{\sigma}_{3}\hat{V}_{2}\mathbf{G}\hat{V}_{2}^{\dagger}\}$. In other words, when the bimode $\mathbf{G}$ traverses the unitary $\hat{V}_{1}$ ($\mathbf{G}\rightarrow\mathbf{G}^{(1)}=\hat{V}_{1}\mathbf{G}\hat{V}_{1}^{\dagger}$) followed by differential detection to acquire $\Delta_{1}=\mathrm{Tr}\{\hat{\sigma}_{3}\mathbf{G}^{(1)}\}$, then the modal SP $s_{1}$ is obtained, and when $\mathbf{G}$ traverses the unitary $\hat{V}_{2}$ ($\mathbf{G}\rightarrow\mathbf{G}^{(2)}=\hat{V}_{2}\mathbf{G}\hat{V}_{2}^{\dagger}$) followed by differential detection to acquire $\Delta_{2}=\mathrm{Tr}\{\hat{\sigma}_{3}\mathbf{G}^{(2)}\}$, then the modal SP $s_{2}$ is obtained. The system depicted in Fig.~\ref{Fig:ModifiedStokesMultiplexing} is thus a measurement system that identifies the SPs of $\mathbf{G}$, each of which corresponds to a weighted degree of coherence of the simplified coherence triad: $(s_{1},s_{2},s_{3})=\tfrac{1}{6}(a_{1}D_{1},a_{2}D_{2},a_{3}D_{3})$.  

\subsection{Summary}

These results allow us to put together the full S-Comm system with the simplified unitaries ($\theta_{\mathrm{o}}=\tfrac{\pi}{2}$ and $\varphi_{\mathrm{o}}=0$); see Fig.~\ref{Fig:ModifiedStokesMultiplexing}. We start at the transmitter with three uncorrelated diagonal bimodes $\mathbf{G}_{j}^{\mathrm{D}}$, $j=1,2,3$, each of which traverses a unitary $\hat{U}_{j}$, where $\hat{U}_{1}$ and $\hat{U}_{2}$ are given in Eq.~\ref{eq:U1U2} and $\hat{U}_{3}=\hat{\mathbb{I}}_{2}$. The diagonal bimodes $\mathbf{G}_{1}^{\mathrm{D}}$ and $\mathbf{G}_{2}^{\mathrm{D}}$ are converted to the bimodes $\mathbf{G}_{1}$ and $\mathbf{G}_{2}$ given in Eq.~\ref{eq:SimplifiedG1G2}, whereas $\mathbf{G}_{3}=\mathbf{G}_{3}^{\mathrm{D}}$ remains diagonal. The three bimodes are combined to yield $\mathbf{G}$ in Eq.~\ref{eq:CombinedBimode}, which is transmitted over the optical channel. The two modes $|1\rangle$ and $|2\rangle$ may correspond to two polarization modes, the modes in two single-mode fibers, two guided modes in a multimode fiber, or two orthogonal spatial modes in free space or underwater. At the receiver, three copies of $\mathbf{G}$ are made and each traverses a unitary $\hat{V}_{j}=\hat{U}_{j}^{\dagger}$ followed by differential detection to yield $\Delta_{j}=a_{j}D_{j}$. The receiver is basically a single-shot Stokes analyzer as we recently demonstrated experimentally in an on-chip photonic circuit \cite{Hashemi26OL}.

\section{Extension to $N>2$}\label{sec:Multidimensional}

\subsection{Multidimensional HS-orthogonality and generalized SPs}

For a multimode partially coherent field with $N_{\mathrm{f}}>2$, we retain the same definition of HS-orthogonality in Eq.~\ref{eq:HSorthogonality} for $N_{\mathrm{f}}\times N_{\mathrm{f}}$ coherence matrices: $\mathbf{G}$ and $\mathbf{G}_{\mathrm{HS}}$ are HS-orthogonal if:
\begin{equation}\label{eq:HSorthogonalNmodes}
\mathrm{Tr}\left\{\left(\mathbf{G}-\frac{1}{N_{\mathrm{f}}}\hat{\mathbb{I}}_{N_{\mathrm{f}}}\right)\left(\mathbf{G}_{\mathrm{HS}}-\frac{1}{N_{\mathrm{f}}}\hat{\mathbb{I}}_{N_{\mathrm{f}}}\right)\right\}=0,
\end{equation}
where $\hat{\mathbb{I}}_{N_{\mathrm{f}}}$ is the $N_{\mathrm{f}}\times N_{\mathrm{f}}$ identity matrix. We refer to these fields as $N$-modes (as a generalization of a bimode). The question we pose is the following: for optical fields spanned by $N_{\mathrm{f}}$~modes, how many HS-orthogonal $N$-modes can be identified?

To answer this question, we first generalize the conventional notion of modal SPs associated with bimodal fields ($N_{\mathrm{f}}=2$) to the multimode scenario ($N_{\mathrm{f}}>2$). An $N_{\mathrm{f}}\times N_{\mathrm{f}}$ Hermitian coherence matrix $\mathbf{G}$ can be expressed in terms of a Hermitian matrix basis $\{\hat{\Lambda}_{\ell}\}$, $\ell=0,\cdots,N_{\mathrm{D}}$, and $\hat{\Lambda}_{0}=\hat{\mathbb{I}}_{N_{\mathrm{f}}}$:
\begin{equation}
\mathbf{G}=\frac{1}{2}\sum_{\ell=0}^{N_{\mathrm{D}}}s_{\ell}\hat{\Lambda}_{\ell},
\end{equation}
where $\{s_{\ell}\}$ are real numbers corresponding to generalized modal SPs. The modal set $\{\hat{\Lambda}_{\ell}\}$ is known as generalized Pauli or Gell-Mann matrices \cite{Kimura03PLA,Bertlmann08JPA}, which have the following two key properties: (1) $\mathrm{Tr}\{\hat{\Lambda}_{\ell}\}=0$ for $\ell\neq0$, so that $s_{0}=\tfrac{2}{N_{\mathrm{f}}}$; and (2) $\mathrm{Tr}\{\hat{\Lambda}_{j}\hat{\Lambda}_{k}\}=2\delta_{jk}$, $j,k=1,\cdots,N_{\mathrm{f}}$, where the normalization factor~2 is introduced for convenience. That is, the generalized Pauli matrices are zero-trace and HS-orthogonal to each other.

The generalized SPs can thus be obtained from $\mathbf{G}$ through the projection: $s_{\ell}=\mathrm{Tr}\{\hat{\Lambda}_{\ell}\mathbf{G}\}$. We express $\mathbf{G}$ as follows:
\begin{equation}
\mathbf{G}=\frac{1}{N_{\mathrm{f}}}\hat{\mathbb{I}}_{N_{\mathrm{f}}}+\frac{1}{2}\vec{s}\cdot\vec{\Lambda},
\end{equation}
where $\vec{s}=(s_{1},s_{2},\cdots,s_{N_{\mathrm{D}}})$ and $\hat{\Lambda}=(\hat{\Lambda}_{1},\hat{\Lambda}_{2},\cdots,\hat{\Lambda}_{N_{\mathrm{D}}})$. Each coherence matrix $\mathbf{G}$, corresponding to an $N$-mode, can therefore be represented geometrically by a vector $\vec{s}$ in a real, $N_{\mathrm{D}}$-dimensional Stokes space. In such a space, there are $N_{\mathrm{D}}$ geometrically orthogonal vectors, which -- according to the definition in Eq.~\ref{eq:HSorthogonalNmodes} -- are HS-orthogonal to each other:
\begin{equation}
\mathrm{Tr}\left\{\left(\mathbf{G}_{1}-\frac{1}{N_{\mathrm{f}}}\hat{\mathbb{I}}_{N_{\mathrm{f}}}\right)\left(\mathbf{G}_{2}-\frac{1}{N_{\mathrm{f}}}\hat{\mathbb{I}}_{N_{\mathrm{f}}}\right)\right\}=\vec{s}_{1}\cdot\vec{s}_{2}=0.
\end{equation}
The identity $\hat{\mathbb{I}}_{N_{\mathrm{f}}}$, which corresponds to the origin in the generalized Stokes space and represents an incoherent $N$-mode, is trivially HS-orthogonal to all other $N$-modes.

\subsection{Separating contributions from HS-orthogonal fields}

We proceed to construct an S-Comm system for $N$-modes. We start with HS-orthogonal $N$-modes that are mutually uncorrelated. As explained above, fields spanned with $N_{\mathrm{f}}$ orthogonal modes can support $N_{\mathrm{D}}$ HS-orthogonal $N$-modes. Superposing these $N$-modes $\mathbf{G}_{j}$, $j=1,\cdots,N_{\mathrm{D}}$ with weights $a_{j}>0$, $\sum_{j=1}^{N_{\mathrm{D}}}a_{j}=1$, the total field is described by the coherence matrix $\mathbf{G}=\sum_{j=1}^{N_{\mathrm{D}}}a_{j}\mathbf{G}_{j}$. Similarly to the bimode scenario in Section~\ref{sec:HSbimodes}, we ask the following question, can we uniquely extract $N_{\mathrm{D}}$ parameters from the total field $\mathbf{G}$ without crosstalk, where each parameter was encoded in a single $N$-mode?

\begin{figure}[t!]
\centering
\includegraphics[width=7cm]{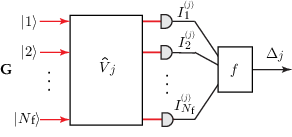}
\caption{Schematic of extracting a parameter from a single contributing $N$-mode in the total $N$-mode field $\mathbf{G}$. The field comprising $N_{\mathrm{f}}$~modes traverses one of $N_{\mathrm{D}}$ unitaries $\hat{V}_{j}$, $j=1,\cdots, N_{\mathrm{D}}$; only one such unitary is depicted here. The modal weights $I_{k}^{(j)}$, $k=1,\cdots,N_{\mathrm{f}}$, are recorded and a function $f$ of the modal weights is formed to yield the differentia $\Delta_{j}=f(I_{1}^{(j)},\cdots,I_{N_{\mathrm{f}}}^{(j)})$. Each unitary extracts a single parameter from $\mathbf{G}$ that encodes a data stream.}
\label{Fig:NmodeDetection}
\end{figure}

At the multimode S-Comm transmitter, $N_{\mathrm{D}}$ mutually uncorrelated HS-orthogonal $N$-modes $\mathbf{G}_{j}$ are prepared (each spanning $N_{\mathrm{f}}$~modes), with each encoding a single data stream in one of its parameters, $D_{j}$. These $N$-modes are then superposed to produce the total field $\mathbf{G}$ that is transmitted over the optical channel. At the receiver, $N_{\mathrm{D}}$~copies of $\mathbf{G}$ are prepared, and each copy is directed to a different unitary $\hat{V}_{j}$ [Fig.~\ref{Fig:NmodeDetection}], after which the modal weights $(I_{1}^{(j)},I_{2}^{(j)},\cdots,I_{N_{\mathrm{f}}}^{(j)})$ associated with the $N_{\mathrm{f}}$~modes are recorded. A function of the modal weights is evaluated to determine the differentia $\Delta_{j}=f(I_{1}^{(j)},I_{2}^{(j)},\cdots,I_{N_{\mathrm{f}}}^{(j)})$. The unitaries $\hat{V}_{j}$ are designed so that $\Delta_{j}=a_{j}D_{j}$, whereupon data streams encoded in the parameters $D_{j}$ or $a_{j}$ are retrieved without crosstalk.

Because the $N$-modes $\mathbf{G}_{j}$ are all HS-orthogonal to each other, they are all geometrically orthogonal in Stokes space. The $N_{\mathrm{D}}$ unitaries $\{\hat{V}_{j}\}$ are devised so as to rotate the Stokes space and align one of the $N$-modes $\mathbf{G}_{j}$ with a fixed axis in the space (the selection of this axis determines the function $f$ that evaluates the differentia $\Delta_{j}$). Determining the unitaries $\hat{V}_{j}$ and the function $f$ explicitly requires first selecting the generalized Pauli matrices $\{\hat{\Lambda}_{j}\}$. We have presented in Ref.~\cite{Abouraddy26JOSAA2} the standard form of the generalized Pauli matrices $\{\hat{\Lambda}_{j}\}$ \cite{Kimura03PLA,Bertlmann08JPA}. This standard definition provides considerable simplification in the structure of the unitaries $\{\hat{V}_{j}\}$ in Fig.~\ref{Fig:NmodeDetection}. Specifically, a subset of $N_{\mathrm{S}}=N_{\mathrm{f}}(N_{\mathrm{f}}-1)$ unitaries can each be realized on a pair of modes rather than the full space of $N_{\mathrm{f}}$~modes, and the associated differentia is defined in the same way as for bimodes, leading to substantial simplification of the receiver. These are the generalized Pauli matrices associated with the \textit{off-diagonal} modal SPs. The remaining $N_{\mathrm{D}}-N_{\mathrm{S}}=N_{\mathrm{f}}-1$ unitaries $\{\hat{V}_{j}\}$ are associated with the \textit{diagonal} modal SPs. For these, the unitaries all correspond to the identity; however, the differentia for each is defined differently; see Ref.~\cite{Abouraddy26JOSAA2} for further details.

\section{Discussion and conclusion}

It is crucial to appreciate that all the unitaries that we have proposed here can be readily realized on a photonic chip using conventional elements. Indeed only phase shifters and fixed symmetric mode couplers suffice to construct all the unitaries utilized here \cite{Bogaerts20Nature,Capmany20Book}. Indeed, on-chip manipulation of multimode partially coherent light has rapidly emerged over the past year as a new photonic platform, including Stokes-tomographic synthesis and reconstruction of arbitrary coherence matrices supported by $N_{\mathrm{f}}=2$ modes \cite{Hashemi26arxivTwoMode}, $N_{\mathrm{f}}=3$ modes \cite{Hashemi26LPR3modes}, and $N_{\mathrm{f}}=4$ modes \cite{Hashemi26arxiv4Modes}, and on-chip diagonalization of coherence matrices via variational processing \cite{roques2024Light,Mor26arxiv} or Stokes tomography \cite{Hashemi26Diagonalization}. Stokes tomography implements a sequence of fixed steps to reconstruct a coherence matrix after estimating its modal SPs \cite{Abouraddy14OL,Kagalwala15SR}. This strategy is not adequate for optical communications where it is usually not feasible to apply a sequence of processes during a bit. The scheme described here thus corresponds to a single-shot Stokes-tomographic strategy that parallelizes in space the steps implemented sequentially in time  Ref.~\cite{Hashemi26arxivTwoMode,Hashemi26LPR3modes,Hashemi26arxiv4Modes}. On-chip single-shot Stokes tomography was recently demonstrated for $N_{\mathrm{f}}=2$ \cite{Hashemi26OL}. The remaining components of an S-Comm system are the modulators and detectors, which can be implemented either off-chip or on-chip.

In conclusion, we have cast the theoretical foundation for our recently proposed dense communication scheme called `Stokes communications' (S-Comm) on a basis of Hilbert-Schmidt (HS) orthogonal optical field configurations. A space of optical fields spanned by $N_{\mathrm{f}}$~conventionally orthogonal modes supports the construction of an $N_{\mathrm{D}}$-dimensional space of $N_{\mathrm{f}}\times N_{\mathrm{f}}$ Hermitian coherence matrices, where $N_{\mathrm{D}}=N_{\mathrm{f}}^{2}-1$. In this new linear vector space, we identify $N_{\mathrm{D}}$ field configurations that are HS-orthogonal, which we have shown can act as information carriers. Superposing $N_{\mathrm{D}}$ mutually uncorrelated, HS-orthogonal fields at a transmitter allows us to retrieve at the receiver $N_{\mathrm{D}}$ data streams, each data stream encoded at the transmitter in a single constituent coherence matrix from the set of $N_{\mathrm{D}}$ HS-orthogonal matrices. Therefore, HS-orthogonality is the underlying logic of S-Comm. These results pave the way towards novel forms of secure and dense optical communications that exploit the rich informational capacity of multimode partially coherent light.

\textbf{Acknowledgments.} This work was funded by the U.S. Office of Naval Research (ONR) under contract N00014-20-1-2789.

\bibliography{diffraction}

@ARTICLE{Abouraddy14OL,
  AUTHOR =       {A. F. Abouraddy and K. H. Kagalwala and B. E. A. Saleh},
  TITLE =        {Two-point optical coherency matrix tomography},
  JOURNAL =      {Opt. Lett.},
  YEAR =         {2014},
  volume =       {39},
  pages =        {2411-2414},
}

@ARTICLE{Kagalwala15SR,
  AUTHOR =       {K. H. Kagalwala and H. E. Kondakci and A. F. Abouraddy and B. E. A. Saleh},
  TITLE =        {Optical coherency matrix tomography},
  JOURNAL =      {Sci. Rep.},
  YEAR =         {2015},
  volume =       {5},
  pages =        {15333},
}

@article{Bryngdahl74JOSA,
  title={Geometrical transformations in optics},
  author={Bryngdahl, O.},
  journal={J. Opt. Soc. Am. A},
  volume={64},
  number={8},
  pages={1092--1099},
  year={1974},
  publisher={Optical Society of America}
}

@article{Berkhout10PRL,
  title={Efficient sorting of orbital angular momentum states of light},
  author={Berkhout, G. C. G. and Lavery, M. P. J. and Courtial, J. and Beijersbergen, M. W. and Padgett, M. J.},
  journal={Phys. Rev. Lett.},
  volume={105},
  pages={153601},
  year={2010},
}

@ARTICLE{Waller12NP,
  AUTHOR =       {L. Waller and G. Situ and J. W. Fleischer},
  TITLE =        {Phase-space measurement and coherence
synthesis of optical beams},
  JOURNAL =      {Nat. Photon.},
  YEAR =         {2012},
  volume =       {6},
  pages =        {474-479},
}

@BOOK{Wolf07Book,
  AUTHOR =       {E. Wolf},
  TITLE =        {Introduction to the Theory of Coherence and Polarization of Light},
  PUBLISHER =    {Cambridge Univ. Press},
  YEAR =         {2007},
  address =      {Cambridge}
}

@ARTICLE{Nardi22OL,
  AUTHOR =       {A. Nardi and S. Divitt and M. Rossi and F. Tebbenjohanns and A. Militaru and M. Frimmer and L. Novotny},
  TITLE =        {Encoding information in the mutual coherence of spatially separated light beams},
  JOURNAL =      {Opt. Lett.},
  YEAR =         {2022},
  volume =       {47},
  pages =        {4588-4591},
}

@ARTICLE{Halder21OL,
  AUTHOR =       {A. Halder and A. Norrman and A. T. Friberg},
  TITLE =        {Poincar{\'e} sphere representation of scalar two-beam interference under spatial unitary transformations},
  JOURNAL =      {Opt. Lett.},
  YEAR =         {2021},
  volume =       {46},
  pages =        {5619-5622},
}

@article{roques2024Light,
  title={Measuring, processing, and generating partially coherent light with self-configuring optics},
  author={C. Roques-Carmes and S. Fan and D. Miller},
  journal={Light Sci. Appl.},
  year={2024},
  volume =       {13},
  pages =        {260},
}

@ARTICLE{Bogaerts20Nature,
  AUTHOR =       {W. Bogaerts and D. P{\'e}rez and J. Capmany and D. A. B. Miller and J. Poon and D. Englund and F. Morichetti and A. Melloni},
  TITLE =        {Programmable photonic circuits},
  JOURNAL =      {Nature},
  YEAR =         {2020},
  volume =       {586},
  pages =        {207–216},
}

@ARTICLE{Miller19AOP,
  AUTHOR =       {D. A. B. Miller},
  TITLE =        {Waves, modes, communications, and optics: a tutorial},
  JOURNAL =      {Adv. Opt. Photon.},
  YEAR =         {2019},
  volume =       {11},
  pages =        {679-825},
}

@ARTICLE{Willner15AOP,
  AUTHOR =       {A. E. Willner and H. Huang and Y. Yan and Y. Ren and N. Ahmed and G. Xie and C. Bao and L. Li and Y. Cao and Z. Zhao and J. Wang and M. P. J. Lavery and M. Tur and S. Ramachandran and A. F. Molisch and N. Ashrafi and S. Ashrafi},
  TITLE =        {Optical communications using orbital angular momentum beams},
  JOURNAL =      {Adv. Opt. Photon.},
  YEAR =         {2015},
  volume =       {7},
  pages =        {66-106},
}

@ARTICLE{Li14AOP,
  AUTHOR =       {G. Li and N. Bai and N. Zhao and C. Xia},
  TITLE =        {Space-division multiplexing: the next frontier in optical communication},
  JOURNAL =      {Adv. Opt. Photon.},
  YEAR =         {2014},
  volume =       {6},
  pages =        {413-487},
}

@ARTICLE{Gamo64PO,
  AUTHOR =       {H. Gamo},
  TITLE =        {Matrix treatment of partial coherence},
  JOURNAL =      {Prog. Opt.},
  YEAR =         {1964},
  volume =       {3},
  pages =        {187-332},
}

@book{Saleh25book,
  AUTHOR =       {B. E. A. Saleh},
  TITLE =        {Quantum Photonics: Bimodes, Qubits, and Biphotons},
  YEAR =         {2025},
  publisher =    {Springer},
  address =      {},
}

@ARTICLE{Abouraddy19Optica,
  AUTHOR =       {A. F. Abouraddy and A. Dogariu and B. E. A. Saleh},
  TITLE =        {Comment on `Polarization coherence theorem'},
  JOURNAL =      {Optica},
  YEAR =         {2019},
  volume =       {6},
  pages =        {829-830},
}

@Book{Capmany20Book,
  AUTHOR =       {J. Capmany and D. P{\'e}rez},
  TITLE =        {Programmable Integrated Photonics},
  Publisher =    {Oxford Univ. Press},
  YEAR =         {2020},
  address =      {Oxford},
}

@ARTICLE{Abouraddy26AOP,
  AUTHOR =       {A. F. Abouraddy and B. E. A. Saleh},
  TITLE =        {Structured coherence: {A} modern perspective on optical coherence as a resource},
  JOURNAL =      {Adv. Opt. Photon.},
  YEAR =         {2026},
  volume =       {18},
  pages =        {775-895},
}

@ARTICLE{Abouraddy26OPN,
  AUTHOR =       {A. F. Abouraddy and M. Harling and A. Shiri and K. C. Toussaint},
  TITLE =        {Taking advantage of structured coherence},
  JOURNAL =      {Opt. Photon. News},
  YEAR =         {2026},
  volume =       {37},
  issue =        {7},
  pages =        {26-33},
}

@ARTICLE{Abouraddy26JOSAA2,
  AUTHOR =       {A. F. Abouraddy and B. E. A. Saleh},
  TITLE =        {Towards dense optical communications with partially coherent light: {II. M}ultimode {S}tokes communications},
  JOURNAL =      {arXiv:2611.15715},
  YEAR =         {2026},
  volume =       {},
  pages =        {},
}

@ARTICLE{Abouraddy26JOSAA1,
  AUTHOR =       {A. F. Abouraddy and B. E. A. Saleh},
  TITLE =        {Towards dense optical communications with partially coherent light: {I. B}imodal {S}tokes communications},
  JOURNAL =      {arXiv:2611.15701},
  YEAR =         {2026},
  volume =       {},
  pages =        {},
}

@ARTICLE{Richardson13NP,
  AUTHOR =       {D. J. Richardson and J. M. Fini and L. E. Nelson},
  TITLE =        {Space-division multiplexing in optical fibers},
  JOURNAL =      {Nat. Photon.},
  YEAR =         {2013},
  volume =       {7},
  pages =        {354-362},
}

@ARTICLE{Hashemi26arxivTwoMode,
  AUTHOR =       {A. Hashemi and A. Shiri and B. E. A. Saleh and A. Blanco-Redondo and A. F. Abouraddy},
  TITLE =        {Programmable on-chip synthesis and reconstruction of partially coherent two-mode optical fields},
  JOURNAL =      {arXiv:2601.09802},
  YEAR =         {2026},
  volume =       {},
  pages =        {},
}

@ARTICLE{Hashemi26arxiv4Modes,
  AUTHOR =       {A. Hashemi and A. Shiri and B. E. A. Saleh and A. Blanco-Redondo and A. F. Abouraddy},
  TITLE =        {On-chip control of the coherence matrix of four-mode partially coherent light: rank, entropy, and modal Stokes parameters},
  JOURNAL =      {arXiv:2601.18797},
  YEAR =         {2026},
  volume =       {},
  pages =        {},
}

@ARTICLE{Hashemi26OL,
  AUTHOR =       {A. Hashemi and A. Shiri and B. E. A. Saleh and A. Blanco-Redondo and A. F. Abouraddy},
  TITLE =        {Single-shot on-chip measurement of the modal Stokes parameters},
  JOURNAL =      {Opt. Lett.},
  YEAR =         {2026},
  volume =       {51},
  pages =        {3489-3492},
}

@ARTICLE{Hashemi26LPR3modes,
  AUTHOR =       {A. Hashemi and A. Shiri and B. E. A. Saleh and A. Blanco-Redondo and A. F. Abouraddy},
  TITLE =        {On-chip measurement of the {S}tokes-{G}ell-{M}ann parameters for three-mode partially coherent light},
  JOURNAL =      {arXiv:2606.12233},
  YEAR =         {2026},
  volume =       {},
  pages =        {},
}

@ARTICLE{Mor26arxiv,
  AUTHOR =       {P.-A. Mor and A. R. Kroo and C. G. Valdez and M. {\v S}imi{\'c} and A. Karnieli and G. Cavicchioli and Z. Sun and V. Grimaldi and S. Fan and O. Solgaard and D. A. B. Miller and C. Roques-Carmes},
  TITLE =        {Separating partially coherent light},
  JOURNAL =      {	arXiv:2603.15517},
  YEAR =         {2026},
  volume =       {},
  pages =        {},
}

@ARTICLE{Milione11PRL,
  AUTHOR =       {G. Milione and H. I. Sztul and D. A. Nolan and R. R. Alfano},
  TITLE =        {Higher-order {P}oincar{\'e} sphere, {S}tokes parameters, and the angular momentum of light},
  JOURNAL =      {Phys. Rev. Lett.},
  YEAR =         {2011},
  volume =       {107},
  pages =        {053601},
}

@ARTICLE{Ip07JLT,
  AUTHOR =       {E. Ip and J. M. Kahn},
  TITLE =        {Digital equalization of chromatic dispersion and polarization mode dispersion},
  JOURNAL =      {J. Lightwave Technol.},
  YEAR =         {2007},
  volume =       {25},
  pages =        {2033-2043},
}

@ARTICLE{Brackett90IEEEJSAC,
  AUTHOR =       {C. A. Brackett},
  TITLE =        {Dense wavelength division multiplexing networks: {P}rinciples and applications},
  JOURNAL =      {IEEE J. Sel. Areas Commun.},
  YEAR =         {1990},
  volume =       {8},
  pages =        {948-964},
}

@Book{Agrawal21Book,
  AUTHOR =       {G. P. Agrawal},
  TITLE =        {Fiber-Optic Communication Systems},
  Publisher =    {John Wiley \& Sons},
  YEAR =         {2021},
  address =      {Hoboken, New Jersey},
}

@incollection{Winzer13chapter,
  author      = "P. J. Winzer and R. Ryf and S. Randel",
  title       = "Spatial multiplexing using multiple-input multiple-output signal processing",
  editor      = "I. P. Kaminow and T. Li and A. E. Willner",
  booktitle   = "Optical Fiber Telecommunications {VI-B}: Systems and Networks",
  publisher   = "Academic Press/Elsevier",
  address     = "",
  year        = 2013,
  pages       = "",
}

@ARTICLE{Abouraddy26OL,
  AUTHOR =       {A. F. Abouraddy and B. E. A. Saleh},
  TITLE =        {Optical cross-purity},
  JOURNAL =      {Opt. Lett.},
  YEAR =         {2026},
  volume =       {51},
  pages =        {833-836},
}

@ARTICLE{Kimura03PLA,
  AUTHOR =       {G. Kimura},
  TITLE =        {The {B}loch vector for {$N$}-level systems},
  JOURNAL =      {Phys. Lett. A},
  YEAR =         {2003},
  volume =       {314},
  pages =        {339-349},
}

@ARTICLE{Bertlmann08JPA,
  AUTHOR =       {R. A. Bertlmann and P. Krammer},
  TITLE =        {Bloch vectors for qudits},
  JOURNAL =      {J. Phys. A: Math. Theor.},
  YEAR =         {2008},
  volume =       {41},
  pages =        {235303},
}

@ARTICLE{Hashemi26Diagonalization,
  AUTHOR =       {A. Hashemi and A. Shiri and B. E. A. Saleh and A. Blanco-Redondo and A. F. Abouraddy},
  TITLE =        {Diagonalizing an optical coherence matrix via on-chip {S}tokes tomography},
  JOURNAL =      {arxiv},
  YEAR =         {2026},
  volume =       {},
  pages =        {},
}

@ARTICLE{Schwinger60PNAS,
  AUTHOR =       {J. Schwinger},
  TITLE =        {Unitary operator bases},
  JOURNAL =      {Proc. Natl. Acad. Sci.},
  YEAR =         {1960},
  volume =       {46},
  pages =        {570-579},
}

@ARTICLE{Falkoff51JOSA,
  AUTHOR =       {D. L. Falkoff and J. E. MacDonald},
  TITLE =        {On the {S}tokes parameters for polarized radiation},
  JOURNAL =      {J. Opt. Soc. Am.},
  YEAR =         {1951},
  volume =       {41},
  pages =        {861-862},
}

@ARTICLE{Fano54PR,
  AUTHOR =       {U. Fano},
  TITLE =        {A {S}tokes-parameter technique for the treatment of polarization in quantum mechanics},
  JOURNAL =      {Phys. Rev.},
  YEAR =         {1954},
  volume =       {93},
  pages =        {121-123},
}

@ARTICLE{Fano57RMP,
  AUTHOR =       {U. Fano},
  TITLE =        {Description of states in quantum mechanics by density matrix and operator techniques},
  JOURNAL =      {Rev. Mod. Phys.},
  YEAR =         {1957},
  volume =       {29},
  pages =        {74-93},
}

@ARTICLE{Hioe81PRL,
  AUTHOR =       {F. T. Hioe and J. H. Eberly},
  TITLE =        {{$N$}-Level coherence vector and higher conservation laws in quantum optics and quantum mechanics},
  JOURNAL =      {Phys. Rev. Lett.},
  YEAR =         {1981},
  volume =       {47},
  pages =        {838-841},
}

@ARTICLE{Siewert22JPC,
  AUTHOR =       {J. Siewert},
  TITLE =        {On orthogonal bases in the {H}ilbert-{S}chmidt space of matrices},
  JOURNAL =      {J. Phys. Commun.},
  YEAR =         {2022},
  volume =       {6},
  pages =        {055014},
}

@ARTICLE{Davenport21OME,
  AUTHOR =       {J. J. Davenport and M. Diab and P. J. Deka and A. Tripathi and K. Madhav and M. M. Roth},
  TITLE =        {Photonic lanterns: a practical guide to filament tapering},
  JOURNAL =      {Opt. Mater. Express},
  YEAR =         {2021},
  volume =       {11},
  pages =        {2639-2649},
}

@ARTICLE{LeonSaval10OE,
  AUTHOR =       {S. G. Leon-Saval and A. Argyros and J. Bland-Hawthorn},
  TITLE =        {Photonic lanterns: a study of light propagation in multimode to single-mode converters},
  JOURNAL =      {Opt. Express},
  YEAR =         {2010},
  volume =       {18},
  pages =        {8430-8439},
}

@ARTICLE{Martinez-Becerril24OE,
  AUTHOR =       {A. C. Martinez-Becerril and S. Luo and L. Li and J. T. R. Pag{\'e} and L. Giner and R. A. Abrahao and J. S. Lundeen},
  TITLE =        {Reconfigurable unitary transformations of optical beam arrays},
  JOURNAL =      {Opt. Express},
  YEAR =         {2024},
  volume =       {32},
  pages =        {41111-41126},
}

\end{document}